\PassOptionsToPackage{dvipsnames}{xcolor}
\documentclass[acmsmall,nonacm,acmthm=false]{acmart}

\usepackage{amsmath,amsthm}
\numberwithin{equation}{section}

\usepackage{graphicx}
\usepackage{tikz}
\usetikzlibrary{matrix}
\usetikzlibrary{positioning}
\usepackage{booktabs}
\usepackage{algpseudocode}
\algnewcommand{\Release}{\textbf{release}\ }
\newcommand{\RPStepName}{RecursiveProjectionStep}
\newcommand{\RPStep}{\textsc{\RPStepName}}

\usepackage[nameinlink,noabbrev]{cleveref}

\setcitestyle{numbers,sort&compress}
\makeatletter\def\NAT@spacechar{~}\makeatother

\usepackage{aliascnt}

\newtheorem{theorem}{Theorem}[section]

\newaliascnt{lemma}{theorem}
\newtheorem{lemma}[lemma]{Lemma}
\aliascntresetthe{lemma}
\crefname{lemma}{lemma}{lemmas}
\Crefname{lemma}{Lemma}{Lemmas}

\newaliascnt{corollary}{theorem}

\aliascntresetthe{corollary}
\crefname{corollary}{corollary}{corollaries}
\Crefname{corollary}{Corollary}{Corollaries}

\newaliascnt{proposition}{theorem}
\newtheorem{proposition}[proposition]{Proposition}
\aliascntresetthe{proposition}
\crefname{proposition}{proposition}{propositions}
\Crefname{proposition}{Proposition}{Propositions}

\theoremstyle{definition}
\newaliascnt{definition}{theorem}
\newtheorem{definition}[definition]{Definition}
\aliascntresetthe{definition}
\crefname{definition}{definition}{definitions}
\Crefname{definition}{Definition}{Definitions}

\theoremstyle{remark}
\newaliascnt{remark}{theorem}

\aliascntresetthe{remark}
\crefname{remark}{remark}{remarks}
\Crefname{remark}{Remark}{Remarks}

\crefname{theorem}{theorem}{theorems}
\Crefname{theorem}{Theorem}{Theorems}

\crefname{lemma}{lemma}{lemmas}
\Crefname{lemma}{Lemma}{Lemmas}

\crefname{corollary}{corollary}{corollaries}
\Crefname{corollary}{Corollary}{Corollaries}

\crefname{proposition}{proposition}{propositions}
\Crefname{proposition}{Proposition}{Propositions}

\crefname{definition}{definition}{definitions}
\Crefname{definition}{Definition}{Definitions}

\crefname{remark}{remark}{remarks}
\Crefname{remark}{Remark}{Remarks}

\newcommand{\M}{\mathcal{M}}
\newcommand{\R}{\mathbb{R}}
\newcommand{\E}{\mathbb{E}}

\usepackage{xcolor}

\title{Improved Consistent Release of Hierarchical Counts}
\author{Christian Janos Lebeda}
\affiliation{\institution{University of Copenhagen}\country{Denmark}}
\author{Rasmus Pagh}
\affiliation{\institution{BARC, University of Copenhagen}\country{Denmark}}
\author{Sia Sejer}
\affiliation{\institution{BARC, University of Copenhagen}\country{Denmark}}

\begin{document}

\begin{abstract}
Given a set of data points, each associated with a leaf of a rooted tree, we study the problem of estimating the number of data points in every subtree under differential privacy.
The aim is to minimize the maximum variance over all subtree estimates while keeping the estimates consistent, i.e., each estimate is the sum of the estimates for its child subtrees.
A common approach measures every subtree count with independent noise and post-processes the measurements, for example by least-squares projection onto consistent estimates. This improves accuracy but leaves the privacy guarantee unchanged.
We show that releasing estimates and enforcing consistency \emph{top-down}, in the style of the Census TopDown algorithm, where the child subtrees of each node are estimated from fresh noisy counts subject to the already released parent estimate, matches or improves on post-processing approaches.
Calibrating the noise so that every estimate has the same variance~$V$, we obtain unbiased, consistent estimates in linear time that satisfy~$\rho$-zCDP with $\rho=\frac{1}{2V}\bigl(1+\max_P\sum_{\ell}\frac{d_\ell(P)-1}{d_\ell(P)+1}\bigr)$, where $d_1(P),d_2(P),\dots$ are the degrees along a root-to-leaf path~$P$, for hierarchies of arbitrary shape.
For deep binary trees this reduces the maximum variance by up to 45\% compared to adding i.i.d.\ Gaussian noise and post-processing for consistency.
Our construction builds on the nominal wavelet transform of Privelet (Xiao, Wang, and Gehrke, TKDE 2011), which uses Laplace noise, and generalizes the Cascade Sampling mechanism of Dharangutte, Gao, Gong, and Wang (AISTATS 2025), which was formulated for complete binary trees.

For complete trees we prove a \emph{matching lower bound}: no factorization mechanism with Gaussian noise achieves smaller maximum variance.
In addition to achieving optimality for complete trees, our top-down mechanism has the advantage that the hierarchy need not be fixed in advance, but can be adaptively extended by expanding a leaf.
We further show that estimates can be rounded (again top-down) to consistent \emph{integers} while remaining unbiased, increasing the variance by less than $1/6$.
Finally, we extend the mechanism to answer a workload of linear queries on the points in every subtree, and show that for complete trees this extension is also optimal among factorization mechanisms with Gaussian noise.
\end{abstract}

\maketitle

\section{Introduction}
\emph{Differential Privacy}~\cite{DworkMNS06} provides a rigorous framework for releasing aggregate statistics while protecting individual data points. 
A fundamental task is to privately release counting queries on hierarchical data while maintaining hierarchy consistency and minimizing the noise added to the counts.
For example, population counts in the United States are reported in a geographical hierarchy spanning the national, state, county, census tract, block group, and census block levels, with each individual contributing to a count at every level~\cite{ghazi2026denoisingcensussuccinctblock}.

We study this problem for data organized in a rooted tree. 
Each data point is associated with a leaf, the count of a leaf is its number of data points, and the count of an internal node is the sum of the counts of its children.
The goal is to privately release an \emph{unbiased} estimate of the count at every node while ensuring \emph{consistency}: the sum of the children's estimates equals the parent's estimate. 
Our objective is to minimize the maximum variance of the released estimates, which is a standard utility measure for counting problems.\footnote{The related problem of minimizing the mean squared error is less interesting for hierarchical data, since an optimal solution typically uses almost all of the privacy budget near the leaves. In \Cref{app:max-weighted} we consider the setting in which we seek to minimize the maximum \emph{weighted} variance, allowing estimates across the tree to have different error guarantees.}
Neighboring datasets differ by adding or removing one data point, and we measure privacy using zero-concentrated differential privacy~\cite{bun2016concentrated}.

A classic approach is to add independent noise to the count at every node. 
Each data point contributes to the count of every node on its root-to-leaf path, so the sensitivity grows with the height of the tree. 
The consistency constraints can then be enforced via post-processing. 
Hay, Rastogi, Miklau, and Suciu~\cite{HayRMS10} showed empirically that projecting independent perturbed counts onto the linear subspace of consistent hierarchical counts can substantially reduce estimation error. 
Further work has shown that post-processing can lead to better accuracy, such as that of \citet{honaker2015efficient} for binary trees, the recursive Census TopDown algorithm~\cite{abowd2022topdown} utilizing a fixed estimate of the parent node, and more recently the BlueDown algorithm~\cite{ghazi2026denoisingcensussuccinctblock} considering more general workloads and structural constraints.

\begin{figure}[t]
\centering
\hfill
\begin{minipage}[t]{0.29\textwidth}
\centering
\begin{tikzpicture}[
    level distance=8.5mm,
    sibling distance=18mm,
    every node/.style={draw, circle, inner sep=1.5pt, minimum size=6mm},
    edge from parent/.style={draw, -}
  ]
  \node {$s$}
    child {node {$x_1$}}
    child {node {$x_2$}}
    child {node {$x_3$}};
\end{tikzpicture}

\smallskip
(a)
\end{minipage}
\hfill
\begin{minipage}[t]{0.57\textwidth}
\centering
\begin{tikzpicture}[
    level distance=8.5mm,
    sibling distance=40mm,
    every node/.style={draw, circle, inner sep=1.5pt, minimum size=6mm},
    edge from parent/.style={draw, -}
  ]
  \node {$s_0$}
    child {node {$s_1$}
      [sibling distance=18mm]
      child {node {$x_1$}}
      child {node {$x_2$}}
    }
    child {node {$s_2$}
      [sibling distance=14mm]
      child {node {$x_3$}}
      child {node {$x_4$}}
      child {node {$x_5$}}
    };
\end{tikzpicture}

\smallskip
(b)
\end{minipage}\hfill
\caption{Examples of hierarchies considered in this paper. (a) A two-level tree with a root node~$s$ and three leaves $(x_1,x_2,x_3)$, where we wish to privately release estimates of coordinates $x_1,x_2,x_3$ and $s=x_1+x_2+x_3$. (b) Given a vector $(x_1,x_2,x_3,x_4,x_5)$ we wish to privately release estimates of coordinates $x_1,x_2,x_3,x_4,x_5$ as well as subtree sums $s_1=x_1+x_2$, $s_2=x_3+x_4+x_5$, and $s_0=x_1+x_2+x_3+x_4+x_5$. In both cases, the estimates should be consistent with a single vector~$\tilde{x}$ of leaf estimates, and their release should satisfy~$\rho$-zero-concentrated differential privacy.
}
\label{fig:hierarchy-examples}
\end{figure}
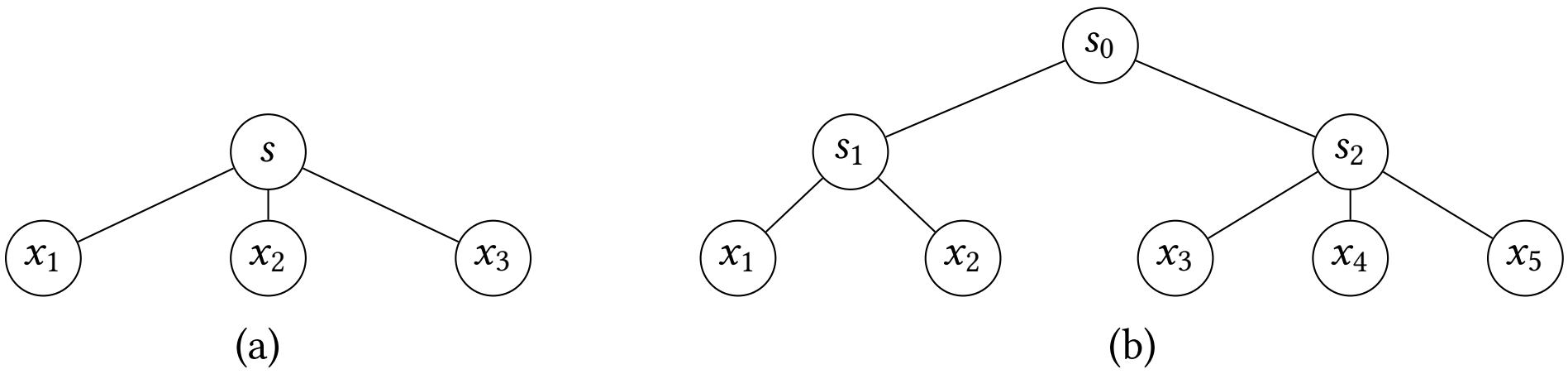

\subsection{Our contribution}\label{sec:contribution}
In this paper, we show that we can achieve hierarchical consistency via a simple, adaptive recursive mechanism that incorporates consistency into the released estimates, and whose privacy we analyze directly at the level of these estimates. 
Like the Census TopDown algorithm~\cite{abowd2022topdown}, our mechanism proceeds top-down. It visits each node once, releases only the resulting consistent estimates, and ensures that all estimates have the same variance.
It can be shown that once an estimate of a parent count has been released, the information needed to estimate its children consists only of their respective deviations from the mean.
Furthermore, we show that for complete trees our mechanism is optimal among factorization mechanisms.
Next, we give a more detailed overview of our results.

\paragraph{A recursive mechanism for arbitrary trees.}
In \Cref{sec:two-level-hierarchy}, we design a simple and computationally efficient Gaussian mechanism, \textsc{RecursiveProjection} (\Cref{fig:recursive-algorithm}). 
The mechanism starts by releasing an estimate of the root, and then recursively releases estimates of the children by projecting onto the affine subspace determined by their parent's estimate. 
This ensures consistency between the children's estimates and the parent's estimate.
By suitably calibrating the noise, the recursive procedure ensures that every estimate has the same variance~$V$ (\Cref{lemma:recursive-step}).
We show (\Cref{lem:path-bound}) that the procedure satisfies~$\rho$-zero-concentrated differential privacy with 
\begin{align*}
    \rho = \tfrac{1}{2V} \left(1 + \max_{P} \sum_{\ell=1}^{h(P)} \tfrac{d_\ell(P) - 1}{d_\ell(P) + 1} \right) \enspace ,
\end{align*}
where the maximum is over all root-to-leaf paths~$P$, and $d_1(P),\dots,d_{h(P)}(P)$ denote the degrees of the internal nodes on~$P$.
A common baseline adds i.i.d.\ Gaussian noise to all node counts and projects onto the consistent subspace.
For complete trees, our privacy loss is never larger than that of this baseline at the same maximum variance, and it is about~$45\%$ smaller for deep binary trees (see \Cref{app:comparison}).
Building on ideas in Privelet~\citep{xiao2011wavelet} and Cascade Sampling~\citep{DharangutteGGW25}, our work is the first to systematically derive tight privacy bounds under Gaussian noise and to show that the resulting mechanism is optimal for complete trees.
\Cref{sec:related-work} contains a more detailed discussion of the relation to this and other past work.

\paragraph{Optimality for complete trees.}
In \Cref{sec:lower-bound}, we show matching lower bounds for complete trees of height~$h$, in which all nodes at level~$\ell$ have the same degree~$d_\ell$.
Formally, let~$Q$ denote the hierarchical counting workload matrix of such a tree.
We show (\Cref{thm:lower-bound}) that its squared~$\gamma_2$ factorization norm, defined in \Cref{sec:lower-bound}, is
\begin{align*}
    \gamma_2^2(Q) = 1 + \sum_{\ell=1}^h \tfrac{d_\ell - 1}{d_\ell + 1} \enspace .
\end{align*}
This follows from an equivalence between hierarchical counting queries on complete trees and a structured family of marginal queries, allowing us to apply lower bound techniques for marginal queries~\cite{lebeda2025weightedfourierfactorizationsoptimal}.
Consequently, \textsc{RecursiveProjection} achieves the minimum maximum variance among Gaussian factorization mechanisms for complete trees. 
Our mechanism is thus both computationally efficient and optimal for the set of complete trees.

\paragraph{Top-down adaptive release.}
The estimate released at a node does not depend on the hierarchy below it and is never revised, so the hierarchy need not be fixed in advance.
One can decide whether and how to split a node based on the estimates released so far, for example when growing a decision tree, and privacy loss is only incurred along the paths that are extended.
Each recursive step depends only on the released parent estimate and the true counts of its children, so subtrees can be processed independently, e.g., in parallel or by different data holders, in linear time and without global covariance computations.
The output distribution is explicit, with variance~$V$ for every estimate, covariance $-V/d$ between two children of a node with~$d$ children, and independence between the estimates inside and outside a subtree given the estimate of its root.

\paragraph{Extensions.}
Since our method is simple, it is easy to adapt and extend to other settings.
In \Cref{sec:integer-valued}, we show how to round the estimates top-down to \emph{consistent, unbiased integers}, increasing the variance by less than $1/6$.
In \Cref{sec:general-workload}, we consider the setting in which each node answers a workload of linear queries on the data in its subtree, for example over a histogram, and show that this extension remains optimal for complete trees.
Finally, \Cref{app:max-weighted} treats the ``weighted'' case where the target variance depends on the node.

\subsection{Background and preliminaries}

\paragraph{Problem definition and notation}

We are given a rooted tree~$T$ and a dataset~$D$ where each data point is associated with a leaf in~$T$. 
Each node~$u$ has a count which we denote~$x_u$, and sometimes we use~$s_u$ for non-leaf nodes. 
The count of any leaf is the number of data points associated with it, and the count of a non-leaf is $s_u=\sum_{v\text{ child of }u}x_v$.

We define the height of a tree as the number of edges on a longest root-to-leaf path. 
The level (or layer) of a node is the number of nodes (itself included) on the root-to-node path. 
For example, the tree in \Cref{fig:hierarchy-examples}(b) has height 2 and its layers are numbered~$1$, $2$, $3$ from root to leaf.
Throughout this paper, we consider different structures of hierarchical trees. 
Our notion of complete trees is this:
\begin{definition}[Complete trees]
    A rooted tree~$T$ is complete if there is a vector~$d$ such that all nodes at level $\ell=1,2,\dots$ have~$d_\ell$ children. 
    \label{def:complete-tree}
\end{definition}

\paragraph{Differential privacy}
We present our results under~$\rho$-zCDP as defined below. 
We consider the neighboring relation where $D, D'$ are neighboring if and only if one can be obtained from the other by adding or removing a single data point. 

\begin{definition}[$\rho$-zero-Concentrated Differential Privacy~\cite{bun2016concentrated}]
    A randomized mechanism $\M : \mathcal{X}^* \rightarrow \mathcal{Y}$ is~$\rho$-zero-Concentrated Differentially Private ($\rho$-zCDP) if for all $D, D' \in \mathcal{X}^*$ such that~$D$ and~$D'$ are neighboring datasets and all $\alpha \in (1,\infty)$, 
    \begin{align*}
        D_\alpha(\M(D) \| \M(D')) \leq \rho \alpha \enspace ,
    \end{align*}
    where $D_\alpha(\M(D) \| \M(D'))$ is the~$\alpha$-R\'enyi divergence between the distributions $\M(D)$ and $\M(D')$. 
\end{definition}

Throughout, the \emph{privacy loss} of a mechanism refers to the smallest~$\rho$ for which it satisfies $\rho$-zCDP, and not to the privacy loss random variable.
We use the following properties of zCDP when analyzing our mechanisms.

\begin{lemma}[Gaussian mechanism~\cite{bun2016concentrated}]\label{lem:gauss-mech}
    A function $f : \mathcal{X}^* \rightarrow \R^k$ has~$\ell_2$-sensitivity~$\Delta_2$ if $\|f(D) - f(D')\|_2\leq \Delta_2$ for all neighboring $D, D' \in \mathcal{X}^*$.
    For such a function, the mechanism that releases a sample from $\mathcal{N}(f(D), \sigma^2 I_k)$ satisfies $(\Delta^2_2/(2\sigma^2))$-zCDP.
\end{lemma}

\begin{lemma}[Adaptive composition and post-processing~\cite{bun2016concentrated}]\label{lem:zcdp-composition}
Let $\M_1:\mathcal{X}^*\rightarrow\mathcal{Y}$ satisfy~$\rho_1$-zCDP, and let $\M_2:\mathcal{X}^*\times\mathcal{Y}\rightarrow\mathcal{Z}$ be such that $\M_2(\cdot,y)$ satisfies~$\rho_2$-zCDP for every $y\in\mathcal{Y}$.
Then the algorithm that computes $Y=\M_1(D)$ and outputs $(Y,\M_2(D,Y))$ satisfies $(\rho_1+\rho_2)$-zCDP.
Moreover, applying to the output of a~$\rho$-zCDP algorithm any randomized function that does not depend on the data yields a~$\rho$-zCDP algorithm.
\end{lemma}

Algorithms that add unbiased, correlated Gaussian noise to linear queries are known as \emph{factorization mechanisms} or \emph{matrix mechanisms}~\cite{li2010matrixmechanism,EdmondsNU20}. 
\Cref{sec:lower-bound} gives the necessary notation and background on factorization mechanisms.
Most of our mechanisms fall into this framework, with the exception of the rounding algorithm in \Cref{sec:integer-valued}.

\subsection{Related work}\label{sec:related-work}
We first discuss the two constructions closest to ours, then methods that post-process noisy measurements, and finally other related work.
In each paragraph, the relation to our work is stated at the end, marked \emph{Comparison}.

\paragraph{Privelet and Cascade Sampling}
Privelet, due to Xiao, Wang, and Gehrke~\cite{xiao2011wavelet}, adds Laplace noise to wavelet coefficients to bound the error of range queries under pure differential privacy.
Its \emph{nominal} wavelet transform, designed for unordered attributes with a hierarchy of arbitrary fan-out, uses centered child counts, followed by mean subtraction and top-down reconstruction.
The noise is scaled so that every level contributes equally to the~$\ell_1$-sensitivity, which bounds the variance of every node count but does not equalize it.
Cascade Sampling, due to Dharangutte, Gao, Gong, and Wang~\cite{DharangutteGGW25}, is a linear-time correlated Gaussian perturbation mechanism for range queries over complete binary trees.
Their motivation is primarily computational, since the recursive structure allows sampling the correlated noise in linear time instead of via a Cholesky factorization.
They also treat continual counting and two-dimensional range queries, analyze the error for all range queries, and handle non-complete binary trees by copying the noise, but leave other kinds of trees to future work.

\emph{Comparison.}
The same recursive step underlies both constructions.
\textsc{ReleaseChildren} coincides with the nominal wavelet transform of Privelet up to the distribution and scale of the noise, and \textsc{RecursiveProjection} specialized to binary trees has the same output distribution as Cascade Sampling, and thus the same privacy guarantees. 
However, the two mechanisms work differently.
Cascade Sampling draws a single Gaussian sample per node, which it adds to the noise of one child and subtracts from the noise of the other, and this is specific to nodes with two children.
We instead add independent noise to each child and project, which works for any number of children.
Our mechanism can thus be seen as a Gaussian version of Privelet and as a variant and generalization of Cascade Sampling.
What is new is that we calibrate Gaussian noise so that every node count has the same variance in hierarchies of arbitrary shape and degree, allow for adaptively exploring the hierarchy, and show that the resulting privacy-utility trade-off is optimal for complete trees. 
In particular, this shows that Cascade Sampling is an optimal factorization mechanism for the maximum variance in complete binary trees.

\paragraph{Noisy measurements with post-processing}
Using consistency to improve the accuracy of noisy hierarchical counts is well established.
\citet{HayRMS10} develop constrained inference for private histograms, including least-squares projection onto the subspace of consistent hierarchical counts, and \citet{honaker2015efficient} studies estimates from noisy binary trees by combining multiple measurements of the same count.
Cumings-Menon and Zhuravlev~\cite{cumingsmenon2025squaresestimationhierarchicaldata} study efficient computation of least-squares estimates for hierarchical data.
The US Census TopDown algorithm~\cite{abowd2022topdown} enforces consistency recursively by estimating child counts subject to a fixed parent estimate, an approach underlying our construction.
More recently, BlueDown~\cite{ghazi2026denoisingcensussuccinctblock} first establishes privacy for noisy measurements and then enforces consistency via post-processing with both a top-down and a bottom-up pass, improving accuracy.
All of these methods account for the privacy loss of the noisy measurements and treat the consistency step as post-processing.
Su, Su, and Wang~\cite{SuSW24} obtain a noise variance reduction of 15--25\% for the 2020 US census while maintaining nearly the same privacy guarantees at each geographic level, by accounting for the composition of the discrete Gaussian measurements with~$f$-DP~\cite{Dong22-GDP}.

\emph{Comparison.}
Our mechanism releases only the consistent estimates and accounts for their privacy loss directly, exploiting the reduced sensitivity of centered child counts.
For the same noise, this costs less than releasing the noisy measurements themselves (\Cref{lemma:recursive-step}). 
This is the key to our improvement over TopDown~\cite{abowd2022topdown}. 
By contrast, the least-squares estimate is a sufficient statistic for Gaussian measurements and thus has the same privacy loss as the measurements (see \Cref{app:comparison}).
Our accounting is not a gain over post-processing in general, since independent node measurements with a suitable non-uniform noise allocation, followed by least squares, have the same output distribution and privacy loss as our mechanism (\Cref{prop:gls-equivalence}).
The top-down view provides this allocation in closed form for trees of any shape, and we show that it is optimal for complete trees.
A comparison with equal noise at every node is given in \Cref{sec:multi level}.
The improvement of \citet{SuSW24} concerns the discrete Gaussian mechanism~\cite{Canonne_Kamath_Steinke_2022}, whereas we focus on the continuous Gaussian mechanism. It is straightforward to convert our results to tight~$f$-DP accounting. Replacing the factor $1/(2\rho)$ by $1/\mu^2$ in all noise terms gives~$\mu$-GDP~\cite{Dong22-GDP}. 
Least-squares methods do not support the top-down adaptive release described in \Cref{sec:contribution}.
Their noise calibration depends on the degrees of the nodes throughout the hierarchy, and adding measurements below a node requires revising earlier estimates.
For histogram workloads (\Cref{sec:general-workload}) we measure the same queries with proportional noise levels at each node, which decouples the coordinates, whereas the covariance matrices propagated by BlueDown reflect the Census measurements, whose noise levels vary across queries and geographic levels.

\paragraph{Other related work} 
ResidualPlanner~\cite{xiao2025residualplannerscalablematrixmechanism} is an optimal factorization mechanism for marginal workloads, for a range of loss functions that includes the maximum variance. 
Weighted Fourier Factorization (WFF)~\cite{lebeda2025weightedfourierfactorizationsoptimal} is optimal for marginals for maximum variance and weighted average variance.
Qardaji, Yang, and Li~\cite{QardajiYL13} study how the branching factor affects the error of hierarchical methods for range queries.
Consistent hierarchical releases are also used beyond the census, for example for attribution reporting~\cite{DawsonGK0KLMMNS23} and origin--destination data~\cite{BoninsegnaSilvestri24}.

\emph{Comparison.}
Our mechanism is a factorization mechanism, and our lower bound builds on results for marginal workloads~\cite{lebeda2025weightedfourierfactorizationsoptimal}.
By the reduction in \Cref{sec:lower-bound}, complete trees are marginal workloads, so ResidualPlanner and WFF are optimal for them as well. However, both techniques compute the noise allocation by solving a convex optimization problem for a workload that is fixed in advance, whereas we give the allocation and the resulting trade-off in closed form, and our mechanism also handles arbitrary and adaptively built trees.
Furthermore, we sample noise in linear time in the size of the tree, while their techniques have quadratic (ResidualPlanner) and log-linear (WFF) running times. 
For unbalanced trees, however, general factorizations can have lower error than our mechanism (see \Cref{sec:conclusion}).
Our privacy bound makes the role of the branching factor explicit through the terms $\frac{d-1}{d+1}$.

\section{Revisiting the TopDown approach} 
\label{sec:two-level-hierarchy}

We next discuss a simplified version of the recursive estimation step in the Census TopDown algorithm~\cite{abowd2022topdown}.
As in the work of \citet{HayRMS10}, which inspired the TopDown algorithm, we consider a single count per node, and impose only the parent--child sum constraint, omitting non-negativity, rounding, invariants, and other constraints of the Census implementation. 
We use continuous Gaussian noise, 
whereas the Census implementation used discrete Gaussian noise~\cite{Canonne_Kamath_Steinke_2022}.

TopDown estimates child counts from noisy measurements subject to consistency with a fixed parent estimate.
We analyze this step directly, scaling the noise to preserve a common variance~$V$ for all estimates, and we account for the privacy loss of releasing the consistent estimates.
Our privacy guarantee is \emph{better} than that of the noisy measurements: unlike the standard TopDown analysis, we show that releasing only the consistent estimates, and not the noisy measurements, is more private.

We first present the properties of our mechanism for a single step, and then show how they naturally extend to the full hierarchy. 
Let $v_1,\dots,v_{d_u}$ be the $d_u\geq 1$ children of a node~$u$, and let $s=x_u=\sum_{i=1}^{d_u} x_{v_i}$ be the count of~$u$, as illustrated in \Cref{fig:hierarchy-examples}(a).
Suppose an unbiased estimate~$\hat{s}$ of~$s$ with variance $V>0$ has already been released.
Our goal is to release unbiased child estimates~$\hat{x}_{v_i}$ each with the same variance~$V$, while ensuring $\sum_i\hat{x}_{v_i}=\hat{s}$.
\textsc{ReleaseChildren}$(u,\hat{s},\tau^2)$ in \Cref{fig:recursive-algorithm} with $\tau^2=\frac{d_u+1}{d_u}V$ achieves this by adding fresh Gaussian noise of variance~$\tau^2$ to each child count and shifting all noisy counts by the same amount so that they sum to~$\hat{s}$, decreasing the variance to~$V$.
It is important that only the consistent estimates, and not the noisy counts~$y_{v_i}$, are released.

\begin{figure}[tp]
\centering
\begin{minipage}{0.85\linewidth}
\begin{algorithmic}[1]
\Require tree~$T$ with root~$r$, target variance~$V$, and true counts~$x_u$ for every node~$u$, where \mbox{$x_u=\sum_{v\text{ child of }u}x_v$} for every non-leaf~$u$
\Ensure consistent, unbiased estimates~$\hat{x}_u$ with $\operatorname{Var}(\hat{x}_u)=V$ for every node~$u$
\State $\hat{x}_r \gets x_r + Z$, where $Z\sim\mathcal N(0,V)$; \Release $\hat{x}_r$
\State \Call{\RPStepName}{$r,\hat{x}_r$}
\Statex
\Procedure{ReleaseChildren}{$u,\hat{s},\tau^2$}
  \State let $v_1,\dots,v_{d_u}$ be the children of~$u$
  \For{$i=1,\dots,d_u$}
    \State $y_{v_i} \gets x_{v_i} + Z_{v_i}$, where $Z_{v_i}\sim\mathcal N(0,\tau^2)$
  \EndFor
  \State $p \gets (\hat{s} - \sum_{i=1}^{d_u} y_{v_i}) / d_u$
  \For{$i=1,\dots,d_u$}
    \State $\hat{x}_{v_i} \gets y_{v_i} + p$; \Release $\hat{x}_{v_i}$ \Comment{now $\sum_i\hat{x}_{v_i}=\hat{s}$}
  \EndFor
\EndProcedure
\Statex
\Procedure{\RPStepName}{$u,\hat{s}$}
  \If{$u$ is not a leaf}
    \State \Call{ReleaseChildren}{$u,\hat{s},\frac{d_u+1}{d_u}V$} \Comment{releases~$\hat{x}_v$ for each child~$v$ of~$u$}
    \For{each child~$v$ of~$u$}
      \State \Call{\RPStepName}{$v,\hat{x}_v$}
    \EndFor
  \EndIf
\EndProcedure
\end{algorithmic}
\end{minipage}
\caption{The mechanism \textsc{RecursiveProjection}: release of hierarchical counts with common variance~$V$. \textsc{ReleaseChildren}$(u,\hat{s},\tau^2)$ is the recursive step with fresh noise variance~$\tau^2$, analyzed in \Cref{lemma:recursive-step} for $\tau^2=\frac{d_u+1}{d_u}V$, and \RPStep{} applies it recursively down the tree, starting from the released root estimate. Only the estimates~$\hat{x}_u$ are released, and the intermediate noisy values~$y_{v_i}$ are kept secret. 
The total running time is linear in the size of~$T$.}
\label{fig:recursive-algorithm}
\end{figure}

\begin{lemma}\label{lemma:recursive-step}
For $V>0$ let $v_1,\dots,v_{d_u}$ be the children of a non-leaf node~$u$.
Suppose we are given an unbiased estimate~$\hat{s}$ of $s=\sum_{i=1}^{d_u} x_{v_i}$ with $\operatorname{Var}(\hat{s})=V$.
Then \textup{\textsc{ReleaseChildren}}$(u,\hat{s},\frac{d_u+1}{d_u}V)$ in \Cref{fig:recursive-algorithm} runs in $O(d_u)$ time and releases values $\hat{x}_{v_1},\dots,\hat{x}_{v_{d_u}}$ with:
\begin{enumerate}
    \item {\bf (Consistency)} $\sum_{i=1}^{d_u}\hat{x}_{v_i} = \hat{s}$,
    \item {\bf (Accuracy)} $\E[\hat{x}_{v_i}]=x_{v_i}$ and $\operatorname{Var}(\hat{x}_{v_i})=V$ for $i=1,\dots,d_u$, over the randomness of the step and the random choice of~$\hat{s}$, and
    \item {\bf (Privacy)} 
    Conditioned on~$\hat{s}$, releasing $\hat{x}_{v_1},\dots,\hat{x}_{v_{d_u}}$ 
    satisfies~$\rho_0$-zCDP with
    \(
    \rho_0=\frac{1}{2V}\cdot\frac{d_u-1}{d_u+1}
    \).
\end{enumerate}
\end{lemma}

\begin{proof}
The running time claim is immediate.
For the consistency, accuracy, and privacy analysis we consider an equivalent implementation of \textsc{ReleaseChildren}, which we call \textsc{ReleaseChildrenCentered}.
It adds noise directly to the centered counts, which allows us to analyze it as a factorization mechanism.
Let $\mathbf1\in\mathbb R^{d_u}$ be the all-ones vector, let $x=(x_{v_1},\dots,x_{v_{d_u}})$ and $Z=(Z_{v_1},\dots,Z_{v_{d_u}})$, and let $P=I-\frac1{d_u}\mathbf1\mathbf1^\top$ be the orthogonal projection onto vectors with coordinate sum zero, so that~$Px$ is the vector of centered counts $x_{v_i}-s/d_u$.
\textsc{ReleaseChildrenCentered} computes $\tilde{c}=Px+Z$ and releases $(\hat{s}/d_u)\mathbf1+P\tilde{c}$.
Pseudocode is given in \Cref{fig:centered-algorithm} in \Cref{app:pseudocode} for reference only, and the proof below is self-contained.
Writing $\overline Z=\frac1{d_u}\sum_{j=1}^{d_u} Z_{v_j}$, both procedures release
\(
\hat{x}_{v_i}=x_{v_i}+\frac{\hat{s}-s}{d_u}+Z_{v_i}-\overline Z
\)
for $i=1,\dots,d_u$, when run with the same noise, so they are equivalent.

Consistency follows since $\sum_i(Z_{v_i}-\overline Z)=0$.
For accuracy, first note that all error terms have mean zero, so the estimates are unbiased.
Second, the fresh noise is independent of~$\hat{s}$, and $\operatorname{Var}(Z_{v_i}-\overline Z)=(1-\frac1{d_u})\frac{d_u+1}{d_u}V=(1-\frac{1}{d_u^2})V$, so $\operatorname{Var}(\hat{x}_{v_i})=\operatorname{Var}(\tfrac{\hat{s}-s}{d_u}) + \operatorname{Var}(Z_{v_i}-\overline Z)=\frac{V}{d_u^2}+(1-\frac{1}{d_u^2})V=V$.

For privacy, we condition on~$\hat{s}$, that is, we fix its value.
\textsc{ReleaseChildrenCentered} releases a post-processing of $\tilde{c}=Px+Z$ with $Z\sim\mathcal N(0,\frac{d_u+1}{d_u}V\,I)$.
In the factorization framework this is the strategy matrix $R=P$ followed by the reconstruction $\tilde{c}\mapsto(\hat{s}/d_u)\mathbf1+P\tilde{c}$.
A neighboring change in the count of~$v_i$ changes~$Px$ by $\pm(e_i-\mathbf1/d_u)$, so $\|P\|_{1\to2}^2=(d_u-1)^2/d_u^2 + (d_u-1)/d_u^2=1-1/d_u$, and releasing~$\tilde{c}$ satisfies~$\rho_0$-zCDP with
\(
\rho_0=\frac{1-1/d_u}{2\cdot\frac{d_u+1}{d_u}V}
=\frac{1}{2V}\cdot\frac{d_u-1}{d_u+1}
\).
The same guarantee holds for $\hat{x}_{v_1},\dots,\hat{x}_{v_{d_u}}$ by post-processing.
\end{proof}

\paragraph{Comparison with prior techniques.}
The update in \textsc{ReleaseChildren},
\begin{equation}\label{eq:fixed-parent-projection}
\hat{x}_{v_i}=y_{v_i}+\frac{\hat{s}-\sum_{j=1}^{d_u} y_{v_j}}{d_u}
\qquad (i=1,\dots,d_u),
\end{equation}
is the Euclidean projection of the noisy vector~$y$ onto the affine subspace of vectors whose coordinates sum to~$\hat{s}$. It is the update rule of the top-down pass of \citet{HayRMS10}, applied to fresh noisy counts rather than to bottom-up estimates.
Up to the distribution and scale of the noise, the step also coincides with the nominal wavelet transform with mean subtraction of Privelet~\cite{xiao2011wavelet}.
A new aspect of our analysis, compared with the standard analysis of TopDown, is that the noisy counts~$y$ are kept secret and only the released estimates are accounted for.
Releasing~$y$, or a sufficient statistic such as the generalized least-squares estimate computed from~$\hat{s}$ and~$y$, would cost $\frac{1}{2V}\cdot\frac{d_u}{d_u+1}$ instead of~$\rho_0$.
The difference, $\frac{1}{2V}\cdot\frac{1}{d_u+1}$, is the cost of the noisy sum $\sum_i y_{v_i}$, an independent measurement of~$s$ with variance $(d_u+1)V$, which the projection replaces by the already released~$\hat{s}$.
With Laplace noise, as in Privelet, there is no corresponding gain, since centering reduces the~$\ell_2$-sensitivity of the child counts from~$1$ to $\sqrt{1-1/d_u}$ but increases their~$\ell_1$-sensitivity to $2(1-1/d_u)$.

\subsection{Multi-level hierarchy} \label{sec:multi level}

We next discuss \textsc{RecursiveProjection} (\Cref{fig:recursive-algorithm}), which releases a full hierarchy.
It first releases the root count with variance~$V$, and then proceeds top-down, applying \textsc{ReleaseChildren} to every internal node~$u$ with the already released estimate of the count of~$u$.
By \Cref{lemma:recursive-step}, the estimates of the children of~$u$ sum to the estimate of~$u$ and have variance~$V$, so all estimates are consistent and have the same variance.

The idea of the privacy analysis is that a change in one data point affects the counts only along one root-to-leaf path. This observation is standard and used in most prior work on hierarchical data. 
Conditioned on the estimates released so far, each step on this path incurs the privacy loss~$\rho_0$ of \Cref{lemma:recursive-step}, steps at other nodes incur none due to parallel composition, and adaptive composition sums the losses along the path.

\begin{lemma}\label{lem:path-bound}
Let~$T$ be a rooted tree, let~$\mathcal{P}_T$ be its set of root-to-leaf paths, and suppose \textup{\textsc{RecursiveProjection}} in \Cref{fig:recursive-algorithm} is run with target variance~$V$. For $P\in \mathcal{P}_T$, let $d_1(P),\dots,d_{h(P)}(P)$ denote the degrees of the internal nodes on~$P$. Then the mechanism satisfies~$\rho$-zero-concentrated differential privacy for
\[
\rho = \tfrac{1}{2V} \cdot \left( 1 + \max_{P\in \mathcal{P}_T} \sum_{\ell=1}^{h(P)} \tfrac{d_\ell(P)-1}{d_\ell(P)+1}\right) \enspace .
\]
\end{lemma}

\begin{proof}
Fix neighboring datasets. They differ in one data point, which belongs to exactly one leaf and therefore determines a unique root-to-leaf path~$P$. The counts of the nodes on~$P$ differ by one, and all other counts are equal.
The root count is released with variance~$V$, contributing privacy loss $1/(2V)$ by \Cref{lem:gauss-mech}.
At the~$\ell$th internal node~$u$ on~$P$, which has $d_u=d_\ell(P)$ children, \textsc{ReleaseChildren} is applied with the released estimate of the count of~$u$ as its parent estimate, and by \Cref{lemma:recursive-step} it incurs privacy loss $\tfrac{1}{2V} \cdot \tfrac{d_\ell(P)-1}{d_\ell(P)+1}$.
Calls to \textsc{ReleaseChildren} for nodes not on~$P$ do not affect the privacy loss, by parallel composition.
Applying \Cref{lem:zcdp-composition} to the releases in the order in which they are made bounds the privacy loss for this neighboring pair by
\[
\tfrac{1}{2V}\left(1 + \sum_{\ell=1}^{h(P)} \tfrac{d_\ell(P)-1}{d_\ell(P)+1}\right).
\]
Taking the maximum over all root-to-leaf paths yields the worst case over neighboring datasets.
\end{proof}

\paragraph{Discussion.}
For a path with degrees $d_1,\dots,d_h$, the privacy parameter of \Cref{lem:path-bound} can alternatively be written as $\rho=\frac{1}{2V}\bigl(h+1-\sum_{\ell=1}^h\frac{2}{d_\ell+1}\bigr)$.
Compared with a direct application of the Gaussian mechanism to the counts, which gives $\rho=\frac{h+1}{2V}$, level~$\ell$ thus saves $\frac{1}{2V}\cdot\frac{2}{d_\ell+1}$. Half of the savings comes from the calibrated top-down step itself, since accounting for the raw values~$y$ would cost $\frac{1}{2V}\cdot\frac{d_\ell}{d_\ell+1}$ per level, and the other half comes from accounting for the released estimates. 
The improvement is most significant for hierarchies with small degrees, and is small for hierarchies with large fan-out, such as geographic hierarchies with tens or hundreds of children per node.

As an example, consider the complete~$d$-ary tree with~$d^{h}$ leaves and suppose we aim for privacy parameter~$\rho$.
Every root-to-leaf path has degree sequence $(d,\dots,d)$, so \Cref{lem:path-bound} gives variance
\(
V = \tfrac{1}{2\rho}\left(1 + h \cdot \tfrac{d-1}{d+1}\right) 
\).
For binary trees the bound $\frac{1}{2V}(1+\frac h3)$ is close to a factor~3 smaller than $\frac{h+1}{2V}$, but at degree~$d$ the saving is only a fraction $\frac{2}{d+1}$ of the cost of that level, for example less than~$10\%$ when $d\geq 20$.

\paragraph{Comparison with projecting node measurements.}
A common alternative adds independent noise to every node count and then computes the consistent least-squares estimate, as in \citet{HayRMS10}, \citet{honaker2015efficient}, and BlueDown~\cite{ghazi2026denoisingcensussuccinctblock}.
\Cref{app:comparison} compares these approaches.
With the same noise variance for every measurement, the maximum variance after projection exceeds ours by a factor that grows with the depth and approaches about~$1.8$, $1.5$, and~$1.3$ for complete trees of degree~$2$, $3$, and~$4$, while a suitable non-uniform allocation of noise across the levels followed by least squares reproduces our output distribution exactly (\Cref{prop:gls-equivalence}).
The appendix also explains why the privacy loss of these methods is the same whether it is accounted for before or after the projection, unlike for \textsc{ReleaseChildren}. Practical advantages of the top-down release are discussed in \Cref{sec:contribution}.

\section{Lower bound for complete trees}\label{sec:lower-bound}

In this section we present a lower bound that applies to any complete tree (see \Cref{def:complete-tree}).
For such trees the lower bound matches our upper bound from \Cref{lem:path-bound}. 
We first briefly discuss the relevant background from the factorization mechanism framework. 
For a workload matrix~$W$, a factorization mechanism is defined by matrices~$L$ and~$R$ such that $W=LR$.
This factorization corresponds to the following differentially private algorithm:
We sample a vector with i.i.d.\ noise $Z \sim \mathcal{N}\left(0,\sigma^2 I_{k}\right)$, where~$k$ is the number of rows of~$R$. 
We then output $L(Rx + Z) = Wx + LZ$ for input vector~$x$, which is an unbiased estimate of the true query answers~$Wx$.
In particular, this technique satisfies~$\rho$-zCDP when $\sigma^2 = \frac{\|R\|_{1\to 2}^2}{2\rho}$, where $\|R\|_{1\to 2}$ is the largest column norm of~$R$.
Factorization mechanisms generalize all mechanisms that add unbiased (correlated) Gaussian noise to linear queries~\cite{EdmondsNU20}, which includes the mechanism in \Cref{fig:recursive-algorithm}. 
For our hierarchical setting, $x$ is the vector of counts for all leaf nodes. 
Each row in the hierarchical workload matrix, which we denote by~$Q$, corresponds to a node in the hierarchy, and each column corresponds to a leaf. 
An entry in the matrix is 1 if the leaf is in the subtree rooted at the node, and it is 0 otherwise.

The error of any factorization mechanism is characterized by the choice of~$L$ and~$R$. 
The largest variance for a factorization mechanism is $\|L\|_{2\to\infty}^2 \|R\|_{1\to 2}^2 / (2\rho)$, where $\|L\|_{2\to\infty}$ is the largest~$\ell_2$ norm of a row of~$L$. 
It is thus lower bounded by the~$\gamma_2$ norm of~$W$ as defined below.

\begin{lemma} [see, e.g.,~\cite{EdmondsNU20,lebeda2025weightedfourierfactorizationsoptimal}]
    The~$\gamma_2$ norm of a matrix~$W$ is defined as
    \[
    \gamma_2(W) := \inf\{\|L\|_{2\to\infty} \|R\|_{1\to 2}: LR = W\}.
    \]
    The maximum variance of any $\rho$-zCDP factorization mechanism for workload~$W$ is at least $\gamma_2^2(W)/(2\rho)$.
    \label{lem:gamma2-lower-bound}
\end{lemma}

Next we show that our mechanism is an optimal factorization mechanism for the maximum variance over complete trees.
In particular, we show that the workload corresponding to a complete tree where all nodes at layer~$\ell$ have exactly~$d_\ell$ child nodes for $d=(d_1,d_2,\dots,d_{h})$ has squared~$\gamma_2$ norm $1 + \sum_{\ell=1}^{h} (d_\ell-1)/(d_\ell+1)$. 
Thus our upper bound of \Cref{lem:path-bound} matches the lower bound.

We prove this statement by showing that complete trees encode a certain class of marginal queries.
The argument uses a lower bound on the~$\gamma_2$ norm of marginal query workloads from~\citep{lebeda2025weightedfourierfactorizationsoptimal}.
The lower bound is characterized by a weight vector. 
By choosing the optimal such vector, we recover a tight lower bound in closed form.

We now recall the definition of a marginal query workload from~\cite{lebeda2025weightedfourierfactorizationsoptimal}.
Consider data points with~$h$ attributes, labeled from~$1$ to~$h$ for convenience, where the~$i$th attribute is from the set $\{0, \ldots, d_i-1\}$.
A \emph{marginal query workload} is a collection of sets of attributes. 
For each set, we enumerate all possible assignments of the attributes and count how many data points agree with each assignment. 
We give a lower bound for a particular marginal workload which is equivalent to count estimates of complete trees. 
The marginal workload of interest contains $h + 1$ sets of increasing size. Each set corresponds to a layer in the tree as we show below.

\begin{theorem}\label{thm:lower-bound}
    Consider a dataset where each data point has~$h$ attributes and the~$i$th attribute is from the domain $\{0,\dots,d_i-1\}$. 
    Let $\mathcal{S} = \{\emptyset,\{1\}, \{1,2\},\dots,\{1,2,\dots,h\}\}$ and let~$W_{\mathcal{S}}$ be the matrix encoding the marginal query workload for~$\mathcal{S}$.
    Next, consider the counting queries on a complete tree of height~$h$ where nodes at level~$i$ have degree~$d_i$, and let~$Q$ be the hierarchical counting workload matrix of the tree.
    Then the workloads~$W_{\mathcal{S}}$ and~$Q$ are equal up to a permutation of rows and columns. 
    Furthermore, we have 
    \[
    \gamma_2^2(W_{\mathcal{S}}) = \gamma_2^2(Q) = 
    1 + \sum_{\ell=1}^{h} \frac{d_\ell-1}{d_\ell+1} \enspace ,
    \]
    which implies that the upper bound of \Cref{lem:path-bound} is optimal among all factorization mechanisms.
\end{theorem}

\begin{figure}[t]
\centering

\resizebox{\linewidth}{!}{%
\begin{tikzpicture}[
    >=latex,
    every node/.style={font=\small},
    tree node/.style={
        circle,
        draw,
        minimum size=8mm,
        inner sep=1pt
    },
    table/.style={
        matrix of nodes,
        nodes={
            draw,
            minimum width=8mm,
            minimum height=6mm,
            anchor=center
        },
        row sep=-\pgflinewidth,
        column sep=-\pgflinewidth,
        nodes in empty cells
    }
]


\node[anchor=east] at (0,3.9)
    {$\mathrm{Marg}_{\emptyset}=$};

\node at (0.3,3.9) {
\begin{tabular}{c}
     55
\end{tabular}
};

\node[anchor=east] at (0,2.6)
    {$\mathrm{Marg}_{\{1\}}=$};

\node at (1.2,2.6) {
\begin{tabular}{ccc}
     0 & 1 & 2\\
\hline
7 & 18 & 30
\end{tabular}
};

\node[anchor=east] at (0,1.0)
    {$\mathrm{Marg}_{\{1,2\}}=$};

\node at (1.4,1.0) {
\begin{tabular}{c|ccc}
      & 0 & 1 & 2\\
\hline
0 & 2 & 7 & 13\\
1 & 5 & 11 & 17
\end{tabular}
};


\node at (3.8,2.5) {\huge$\Longleftrightarrow$};


\node[tree node] (r) at (9.0,4.0) {55};

\node[tree node] (a) at (5.8,2.5) {7};
\node[tree node] (b) at (9.0,2.5) {18};
\node[tree node] (c) at (12.2,2.5) {30};


\node[tree node] (a1) at (5.1,0.9) {2};
\node[tree node] (a2) at (6.5,0.9) {5};

\node[tree node] (b1) at (8.3,0.9) {7};
\node[tree node] (b2) at (9.7,0.9) {11};

\node[tree node] (c1) at (11.5,0.9) {13};
\node[tree node] (c2) at (12.9,0.9) {17};

\draw (r)--(a);
\draw (r)--(b);
\draw (r)--(c);

\draw (a)--(a1);
\draw (a)--(a2);

\draw (b)--(b1);
\draw (b)--(b2);

\draw (c)--(c1);
\draw (c)--(c2);

\end{tikzpicture}%
}

\caption{Equivalent representations of hierarchical data as marginal queries and as a rooted tree.}
\label{fig:marginals-reduction}
\end{figure}
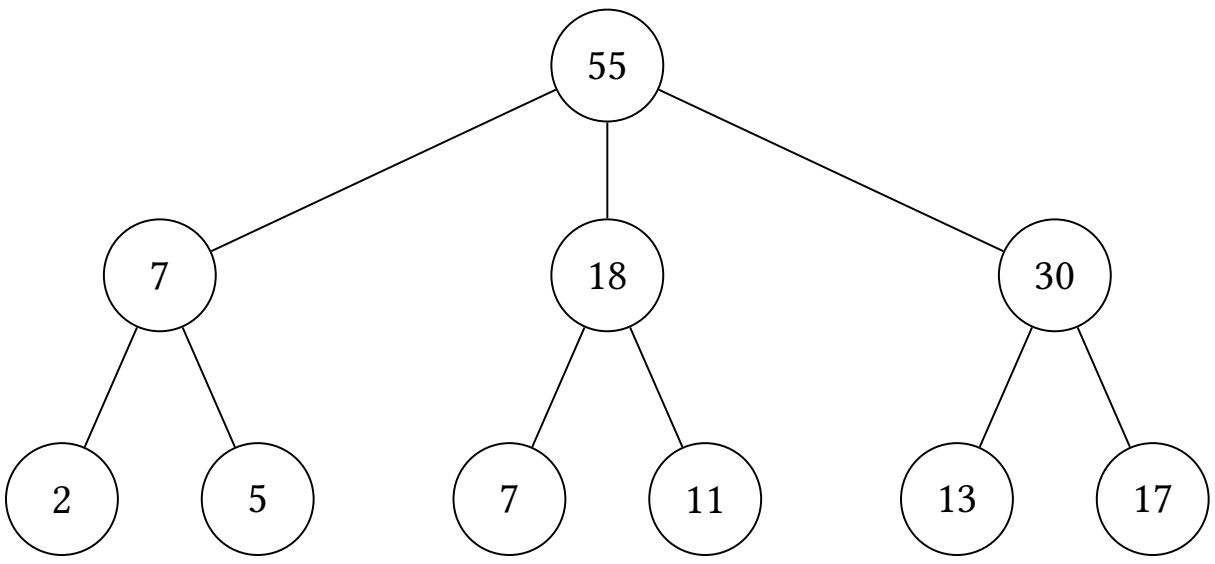

We prove the theorem in two parts. First, we show the equivalence between the marginal queries and the tree workload. 
See \Cref{fig:marginals-reduction} for a small example of the reduction, which we describe formally in the lemma below. 
Then we build on a general lower bound for marginals to get the explicit value of $\gamma_2(W_{\mathcal{S}})$.

\begin{lemma}\label{lem:tree-as-marginals}
    The marginal query workload~$W_{\mathcal{S}}$ and the tree-based workload~$Q$ described in \Cref{thm:lower-bound} are equivalent. 
    Specifically, the matrices are equal up to a permutation of rows and columns. In particular, this implies that $\gamma_2(W_{\mathcal{S}}) = \gamma_2(Q)$.
\end{lemma}

\begin{proof}
    Consider a complete tree where every node at level~$i$ has degree~$d_i$.     
    Label the~$d_i$ children as $0, \dots, d_i - 1$ in arbitrary order, e.g., from left to right, and label the path towards a particular child node similarly. 
    Then any path to any node in the tree~$T$ can be considered as a prefix string. 
    In particular, each node (internal node or leaf) $u$ at level~$i$ can be uniquely defined as: 
    \begin{align*}
        u = (u_1, \dots, u_{i-1}) \in \prod_{j=1}^{i - 1} \{0, \dots, d_j - 1\} \enspace ,
    \end{align*}
    where, for $1 \le j \le h$, $u_j \in \{0, \dots, d_j - 1\}$ describes the edge in~$T$ used at level~$j$.
    The root corresponds to~$\emptyset$, interpreted as the empty string. 
    Recall that the marginal workload is defined by
    \begin{align*}
        \mathcal{S} = \{ \emptyset, \{1\}, \{1,2\}, \dots, \{1,2,\dots,h\}\} \enspace .
    \end{align*}
    For each $S_i = \{1, \dots, i\}$, the marginal query workload~$W_{\mathcal{S}}$ counts the number of points that agree with the first~$i$ attributes of an assignment~$a$. 
    Associate this query with the unique node~$u$ at level $i + 1$ with the unique prefix string $u = a = (a_1, \dots, a_i)$. 
    This exactly defines the relation between the rows of~$W_{\mathcal{S}}$ and those of~$Q$.
    Formally, consider any leaf $u = (u_1, \dots, u_h)$. 
    Writing~$1[P]$ for the value that is~$1$ if the predicate~$P$ is true and~$0$ otherwise, the entries of the hierarchical counting workload matrix are $Q_{v,u} = 1[v \text{ is a prefix of } u]$, and the corresponding entries of the marginal workload are $(W_{\mathcal{S}})_{(S_i,a),u} = 1[(u_1, \dots, u_i) = a]$.
    Thus the workload matrices are identical up to permutations. 
    As the~$\gamma_2$-norm is invariant under row-column permutations, this implies that $\gamma_2(Q) = \gamma_2(W_{\mathcal{S}})$. 
\end{proof}

Before we prove the second part of the theorem, we restate a result lower bounding the~$\gamma_2$ norm for general marginal workloads.

\begin{theorem}[Follows from~{\cite[Theorem~10]{lebeda2025weightedfourierfactorizationsoptimal}}]\label{thm:general-marginals-lower-bound}
    Let~$W_{\mathcal{S}}$ be a marginal workload matrix for query set~$\mathcal{S}$. For any $S \in \mathcal{S}$ denote by $\vert U_S \vert = \prod_{j \in S} d_j$ the domain size of the marginal query defined by~$S$.
    Let $p:\mathcal{S}\to [0,1]$ be a weight function such that $\sum_{S \in \mathcal{S}} p(S) = 1$.
    Then we have that
    \[
    \gamma_2(W_{\mathcal{S}}) \geq
    \sum_{R \in \mathcal{S}_{\downarrow}}\left(\prod_{j \in R}(d_j-1)\right)\sqrt{\sum_{\substack{S\in \mathcal{S}\\S\supseteq R}}\frac{p(S)}{|U_S|^2}},
    \]
    where $\mathcal{S}_{\downarrow}$ is the collection of sets~$R$ which are subsets of~$S$ for some $S \in \mathcal{S}$. 
    Furthermore, for the maximum over weight functions~$p$, the inequality holds with equality.
\end{theorem}

We are now ready to prove the second part of the theorem. In the lemma below we use the weight function~$p$ that maximizes the lower bound expression. For general marginal workloads such a weight function can be found numerically through a simple optimization process. We present a closed form for the weight function for our structured workload.

\begin{lemma}\label{lem:marginal-tree-lower-bound}
    Let $C^{-1} = 1 + \sum_{\ell=1}^{h} \frac{d_\ell - 1}{d_\ell + 1}$ and define $p \in \mathbb{R}^{h + 1}$ such that $p_0 = C - \frac{C}{(d_1 + 1)^2}$, 
    $p_{h} = \frac{C \cdot d_{h}^2}{(d_{h} + 1)^2}$, 
    and $p_i = \frac{C \cdot d_i^2}{(d_i + 1)^2} - \frac{C}{(d_{i+1}+1)^2}$ for $1 \leq i \leq h-1$. If we set $p(S) = p_{|S|}$ then we have for the workload~$W_{\mathcal{S}}$ from \Cref{thm:lower-bound}

    \[
    \sum_{R \in \mathcal{S}_{\downarrow}}\left(\prod_{j \in R}(d_j-1)\right)\sqrt{\sum_{\substack{S\in \mathcal{S}\\S\supseteq R}}\frac{p(S)}{|U_S|^2}} = \sqrt{1 + \sum_{\ell=1}^{h} \frac{d_\ell-1}{d_\ell+1}} \enspace .
    \]
\end{lemma}

\begin{proof}[Proof summary]
    The full proof is given in \Cref{app:lower-bound-proof}. We summarize it here.
    Since~$\mathcal{S}$ consists of prefixes, whether $S \supseteq R$ holds depends only on $|S|$ and the largest attribute in~$R$.
    The left-hand side can therefore be rewritten as a sum over assignments, grouped by their largest non-zero attribute~$m$. With $D_m := \prod_{j=1}^m d_j$ there are $(d_m - 1)D_{m-1}$ such assignments for $m \geq 1$, and one for $m = 0$.
    The weights are chosen such that $\sum_{k=m}^{h} p_k/D_k^2$ telescopes to $C/(D_{m-1}^2(d_m+1)^2)$ for $m \geq 1$ and equals~$C$ for $m = 0$, so the left-hand side equals $\sqrt{C}\bigl(1 + \sum_{m=1}^{h} \tfrac{d_m-1}{d_m+1}\bigr) = 1/\sqrt{C}$.
\end{proof}

Combining the partial results above yields the theorem.

\begin{proof}[Proof of \Cref{thm:lower-bound}]
  \Cref{lem:tree-as-marginals} shows that the workloads are equivalent as claimed. By \Cref{thm:general-marginals-lower-bound} with the weight function of \Cref{lem:marginal-tree-lower-bound} we have $\gamma_2^2(W_{\mathcal{S}}) \geq 1 + \sum_{m=1}^{h} \frac{d_m - 1}{d_m + 1}$. Since the mechanism in \Cref{fig:recursive-algorithm} is a factorization mechanism, \Cref{lem:path-bound} and \Cref{lem:gamma2-lower-bound} imply the upper bound $\gamma_2^2(W_{\mathcal{S}}) \leq 1 + \sum_{m=1}^{h} \frac{d_m - 1}{d_m + 1}$. Thus, $\gamma_2^2(W_{\mathcal{S}}) = \gamma_2^2(Q) = 1 + \sum_{m=1}^{h} \frac{d_m - 1}{d_m + 1}$ as claimed.
\end{proof}

\section{Post-processing into integer-valued estimates}\label{sec:integer-valued}
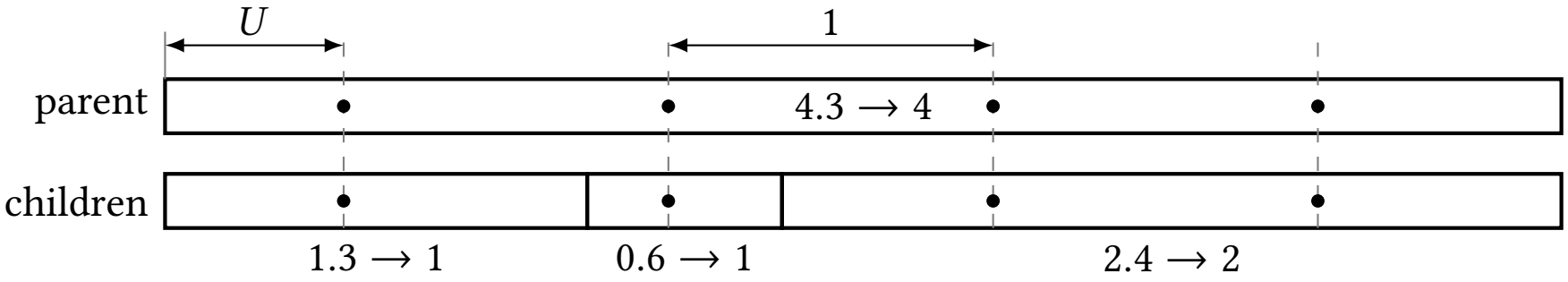
\begin{figure}[t]
\centering
\begin{tikzpicture}[x=2.4cm,y=1cm,>=latex]
  \draw[thick] (0,1.0) rectangle (4.3,1.4);
  \draw[thick] (0,0.3) rectangle (1.3,0.7);
  \draw[thick] (1.3,0.3) rectangle (1.9,0.7);
  \draw[thick] (1.9,0.3) rectangle (4.3,0.7);
  \foreach \k in {0,1,2,3} {
    \draw[dashed,gray] (\k+0.55,0.3) -- (\k+0.55,1.75);
    \fill (\k+0.55,0.5) circle (1.4pt);
    \fill (\k+0.55,1.2) circle (1.4pt);
  }
  \node[fill=white,inner sep=1.5pt] at (2.15,1.2) {\small $4.3 \to 4$};
  \node at (0.65,0.08) {\small $1.3 \to 1$};
  \node at (1.6,0.08) {\small $0.6 \to 1$};
  \node at (3.1,0.08) {\small $2.4 \to 2$};
  \draw[gray] (0,1.4) -- (0,1.75);
  \draw[<->] (0,1.65) -- node[above,inner sep=2pt] {\small $U$} (0.55,1.65);
  \draw[<->] (1.55,1.65) -- node[above,inner sep=2pt] {\small $1$} (2.55,1.65);
  \node[left] at (0,1.2) {\small parent};
  \node[left] at (0,0.5) {\small children};
\end{tikzpicture}
\caption{Rounding by systematic sampling with unequal probabilities. The values~$1.3$, $0.6$ and~$2.4$ of the children of a node are laid out as adjacent intervals. A grid with unit spacing and a uniformly random shift~$U$ is placed on the line, and each value is rounded to the number of grid points in its interval. The same grid rounds the parent, whose interval is the union of the intervals of its children, so the rounded values remain consistent.}
\label{fig:systematic-sampling}
\end{figure}

The estimates produced by our mechanism are real-valued, but they can be rounded to integers while preserving consistency and unbiasedness, at the cost of a small additive increase in variance.
Our rounding is based on \emph{systematic sampling with unequal probabilities}, due to Madow~\cite{Madow49} (see also Till\'e~\cite{Tille06}).
Given non-negative real values laid out as adjacent intervals on a line, this method places a grid with unit spacing and a uniformly random shift on the line, and rounds each value to the number of grid points in its interval (\Cref{fig:systematic-sampling}).
Each value is rounded to its floor or ceiling, the expected number of grid points in an interval equals its length, and the rounded values sum to the floor or ceiling of the sum.
We extend this to a hierarchy by using the same shifted grid at every level.
Since the interval of a node is the union of the intervals of its children, the rounded children sum exactly to the rounded parent, and a single uniform random number suffices for the whole tree.
We are not aware of previous applications of systematic sampling in differential privacy.
\citet{Cox87} studies the analogous problem of unbiased controlled rounding of two-way tables with fixed margins in statistical disclosure control.

The procedure can be implemented top-down using only the fractional parts of the estimates, which also handles negative values.
Here $\lfloor x\rfloor$ denotes the largest integer that is at most~$x$, also for negative~$x$, so that the fractional part $x-\lfloor x\rfloor$ always lies in $[0,1)$.
Each node passes a shifted offset to its children, as shown in the pseudocode in \Cref{fig:rounding-algorithm}.

\begin{figure}[t]
\centering
\begin{minipage}{0.85\linewidth}
\begin{algorithmic}[1]
\Require tree~$T$ with root~$r$ and real values~$\hat{x}_u$ for every node~$u$, where $\hat{x}_u=\sum_{v\text{ child of }u}\hat{x}_v$ for every non-leaf~$u$
\Ensure integers $z_u\in\{\lfloor\hat{x}_u\rfloor,\lceil\hat{x}_u\rceil\}$ with $z_u=\sum_{v\text{ child of }u}z_v$ for every non-leaf~$u$ and $\E[z_u]=\hat{x}_u$ for every node~$u$
\State $f_u\gets\hat{x}_u-\lfloor\hat{x}_u\rfloor$ for every node~$u$
\State draw~$U$ uniformly from $[0,1)$; \quad $z_r\gets\lfloor\hat{x}_r\rfloor+1[U<f_r]$
\State \Call{RoundTopDown}{$r,U$}
\Statex
\Procedure{RoundTopDown}{$u,U$} \Comment{$U\in[0,1)$ and $z_u=\lfloor\hat{x}_u\rfloor+1[U<f_u]$}
  \If{$u$ is not a leaf}
    \State $S\gets0$
    \For{each child~$v$ of~$u$, in a fixed order}
      \State $U_v\gets(U-S)-\lfloor U-S\rfloor$; \quad $z_v\gets\lfloor\hat{x}_v\rfloor+1[U_v<f_v]$; \quad $S\gets S+f_v$
      \State \Call{RoundTopDown}{$v,U_v$}
    \EndFor
  \EndIf
\EndProcedure
\end{algorithmic}
\end{minipage}
\caption{Unbiased rounding of consistent real values to consistent integers, analyzed in \Cref{lemma:rounding}. Here~$1[P]$ is~$1$ if the predicate~$P$ is true and~$0$ otherwise, and $\lfloor a\rfloor$ is the largest integer that is at most~$a$, also for negative~$a$. Applied to the output of \textsc{RecursiveProjection}, the rounding is post-processing and does not affect the privacy guarantee.}
\label{fig:rounding-algorithm}
\end{figure}

\begin{lemma}\label{lemma:rounding}
Let~$\hat{x}$ be real values on the nodes of a tree with $\hat{x}_u=\sum_{v\text{ child of }u}\hat{x}_v$ for every non-leaf~$u$.
The integers~$z$ computed in \Cref{fig:rounding-algorithm} satisfy $z_u\in\{\lfloor\hat{x}_u\rfloor,\lceil\hat{x}_u\rceil\}$ and $\E[z_u]=\hat{x}_u$ for every node~$u$, and $z_u=\sum_{v\text{ child of }u}z_v$ for every non-leaf~$u$.
The computation takes linear time and uses a single uniform random number from $[0,1)$.
\end{lemma}

The lemma follows from the description in terms of the shifted grid. A formal proof for the top-down implementation is given in \Cref{app:pseudocode}.
Applied to the output of \textsc{RecursiveProjection}, the rounding costs at most~$\frac16$ in variance:

\begin{theorem}\label{thm:rounding}
Let~$\hat{x}$ be the output of \textup{\textsc{RecursiveProjection}} with target variance $V>0$, and let~$z$ be the output of \Cref{fig:rounding-algorithm} applied to~$\hat{x}$ with fresh randomness.
Then~$z$ consists of consistent integers with~$z_u\ge0$ whenever~$\hat{x}_u\ge0$, it satisfies the same privacy guarantee as~$\hat{x}$ (\Cref{lem:path-bound}), and for every node~$u$, $\E[z_u]=x_u$ and
\[
\operatorname{Var}(z_u)=V+\frac16-\sum_{n\ge1}\frac{e^{-2\pi^2n^2V}}{\pi^2n^2}<V+\min\Bigl\{\frac16,\sqrt{2V/\pi}\Bigr\}.
\]
\end{theorem}

\begin{proof}
Consistency, integrality, and $z_u\in\{\lfloor\hat{x}_u\rfloor,\lceil\hat{x}_u\rceil\}$ are \Cref{lemma:rounding}, and the privacy guarantee is preserved since the rounding uses randomness independent of the data and is thus post-processing (\Cref{lem:zcdp-composition}).
Fix a node~$u$ and write $f=\hat{x}_u-\lfloor\hat{x}_u\rfloor$.
By \Cref{lemma:rounding}, conditioned on~$\hat{x}$ the variable $z_u-\lfloor\hat{x}_u\rfloor$ takes values in $\{0,1\}$ with mean~$f$, so $\E[z_u\mid\hat{x}]=\hat{x}_u$ and $\operatorname{Var}(z_u\mid\hat{x})=f(1-f)$.
Hence $\E[z_u]=\E[\hat{x}_u]=x_u$, and by the law of total variance, $\operatorname{Var}(z_u)=\operatorname{Var}(\hat{x}_u)+\E[f(1-f)]=V+\E[f(1-f)]$.
To compute $\E[f(1-f)]$, we expand $f(1-f)$ in a Fourier series, which gives
\[
f(1-f)=\frac16-\sum_{n\ge1}\frac{\cos(2\pi nf)}{\pi^2n^2}\qquad\text{for }f\in[0,1],
\]
with absolute convergence.
The coefficients follow from
\[
\int_0^1 f(1-f)\,df=\frac16\qquad\text{and}\qquad\int_0^1 f(1-f)\cos(2\pi nf)\,df=-\frac{1}{2\pi^2n^2},
\]
where the latter is obtained by integrating by parts twice.
Since~$x_u$ is an integer and $\cos(2\pi n\,\cdot)$ has period~$1$, we have $\cos(2\pi nf)=\cos(2\pi n(\hat{x}_u-x_u))$, where $\hat{x}_u-x_u\sim\mathcal N(0,V)$, so $\E[\cos(2\pi nf)]=e^{-2\pi^2n^2V}$, using that $\E[\cos(tX)]=e^{-t^2V/2}$ for $X\sim\mathcal N(0,V)$.
Taking expectations term by term gives the exact expression, which is less than $V+\frac16$.
Finally, $f(1-f)\le\min\{f,1-f\}$, which is the distance from~$\hat{x}_u$ to the nearest integer and hence at most $|\hat{x}_u-x_u|$, whose expectation is $\sqrt{2V/\pi}$. The inequality is strict with positive probability, so $\E[f(1-f)]<\sqrt{2V/\pi}$.
\end{proof}

For~$V\ge1$ the increase in variance is within $10^{-9}$ of~$\frac16$, and for small~$V$ it is approximately $\sqrt{2V/\pi}-V$.
To obtain variance at most~$V$ after rounding, one can run the mechanism with target variance $V-\frac16$, which by \Cref{lem:path-bound} increases~$\rho$ by a factor $V/(V-\frac16)$.
Some increase is to be expected. Even rounding a single estimate to the nearest integer, which is unbiased since the noise is symmetric and the true count is an integer, increases the variance by about~$\frac1{12}$ (Sheppard's correction).
The Census TopDown algorithm~\cite{abowd2022topdown} and BlueDown~\cite{ghazi2026denoisingcensussuccinctblock} start from integer-valued measurements with discrete Gaussian noise, but the consistent estimates computed from them combine measurements with fractional weights and are not integers in general.
They obtain integer estimates by deterministic optimization that enforces integrality together with non-negativity and other structural constraints, and their final estimates are therefore not unbiased in general.
We note that non-negativity cannot be enforced in the same way, since a non-negative estimator that is unbiased for a count of~$0$ must be identically~$0$.

\section{Linear query workloads at every node}\label{sec:general-workload}
\newcommand{\estZ}{\mathbf{\hat{z}}}
\newcommand{\estS}{\mathbf{\hat{s}}}
\newcommand{\Wx}{W\textbf{x}}
\newcommand{\bx}{\mathbf{x}}
In this section, we generalize the mechanism in \Cref{sec:two-level-hierarchy} from counts to linear queries on vectors.
Each leaf~$v$ has an input vector $\bx_v \in \R^m$, and for a node~$u$ we let~$\bx_u$ denote the sum of the vectors of the leaves in the subtree of~$u$.
Given a workload matrix $W \in \R^{n \times m}$, the goal is to release an unbiased estimate~$\estZ_u$ of~$W\bx_u$ for every node~$u$, such that the estimates are consistent, meaning that the estimate of a node is the sum of the estimates of its children.
Equivalently, let~$\bx$ be the concatenation of the leaf vectors and let~$Q$ be the hierarchical counting workload matrix of the tree, with rows indexed by nodes and columns indexed by leaves (\Cref{sec:lower-bound}).
The goal is then to answer the workload $Q \otimes W$ on~$\bx$, since the block of $(Q \otimes W)\bx$ that corresponds to node~$u$ is~$W\bx_u$.
Neighboring inputs differ in the vector of one leaf, by a vector of~$\ell_2$-norm at most~$1$.

\paragraph{Mechanism}
Fix a factorization $W = LR$ with $L \in \R^{n \times k}$ and $R \in \R^{k \times m}$.
We apply \textsc{RecursiveProjection} with target variance~$V$ to each coordinate of the vectors~$R\bx_u$ independently, and multiply the resulting estimates by~$L$.
Written out, the root is released as $\estZ_r = L(R\bx_r + \boldsymbol{\nu}_r)$ with $\boldsymbol{\nu}_r \sim \mathcal{N}(0, V I_k)$.
The recursive step, \textsc{VectorReleaseChildren}, adds fresh noise $\mathcal{N}(0, \tfrac{d_u+1}{d_u} V I_k)$ to~$R\bx_v$ for each child~$v$ of~$u$, multiplies by~$L$, and shifts all resulting vectors by the same vector so that they sum to~$\estZ_u$.
Pseudocode is given in \Cref{fig:vector-recursive-algorithm} in \Cref{app:vector-details}.
As in \Cref{sec:two-level-hierarchy}, only the consistent estimates are released.
The privacy guarantee depends on~$R$ through its~$\ell_2$-sensitivity~$\Delta_R$, the largest value of $\|R(\bx_v - \bx_v')\|_2$ over neighboring inputs.
For changes of~$\ell_2$-norm at most~$1$ this is the spectral norm of~$R$.

\begin{lemma}\label{lem:vector-recursive-step}
    Let $v_1, \dots, v_{d_u}$ be the children of a non-leaf node~$u$, and suppose we are given an unbiased estimate~$\estS$ of~$W\bx_u$ with covariance $V LL^T$.
    Then \textsc{VectorReleaseChildren}$\left(u, \estS, \tfrac{d_u+1}{d_u}V\right)$ releases $\estZ_{v_1}, \dots,\estZ_{v_{d_u}}$ with:
    \begin{enumerate}
        \item \textbf{(Consistency)} $\sum_{i=1}^{d_u} \estZ_{v_i} = \estS$,
        \item \textbf{(Accuracy)} $\E\left[ \estZ_{v_i} \right] = W\bx_{v_i}$ and $Cov\left( \estZ_{v_i} \right) = V LL^T$ for $i = 1, \dots, d_u$, over the randomness of the step and the random choice of~$\estS$, and
        \item \textbf{(Privacy)} Conditioned on~$\estS$, releasing $\estZ_{v_1}, \dots,\estZ_{v_{d_u}}$ satisfies~$\rho_0$-zCDP with $\rho_0 = \tfrac{\Delta_R^2}{2V} \cdot \tfrac{d_u-1}{d_u+1}$.
    \end{enumerate}
\end{lemma}

\begin{lemma}\label{lem:multi-level-vector}
    Let~$T$ be a rooted tree, let~$\mathcal{P}_T$ be its set of root-to-leaf paths, and for $P \in \mathcal{P}_T$ let $d_1(P), \dots, d_{h(P)}(P)$ denote the degrees of the internal nodes on~$P$.
    The mechanism with target variance~$V$ releases consistent, unbiased estimates~$\estZ_u$ of~$W\bx_u$ with covariance $V LL^T$ for every node~$u$, and it satisfies~$\rho$-zCDP for
    \begin{align*}
        \rho = \tfrac{\Delta_R^2}{2V} \left( 1 + \max_{P \in \mathcal{P}_T} \sum_{\ell = 1}^{h(P)} \tfrac{d_\ell(P) - 1}{d_\ell(P) + 1} \right) \enspace .
    \end{align*}
    In particular, every released answer has variance at most $V\|L\|_{2\to\infty}^2$.
\end{lemma}

The proofs follow those of \Cref{lemma:recursive-step,lem:path-bound} and are given in \Cref{app:vector-details}.
In brief, the step is a post-processing of the centered vectors $R\bx_{v_i} - \tfrac{1}{d_u}\sum_j R\bx_{v_j}$ with added Gaussian noise.
A neighboring change shifts these by a vector of squared norm at most $\tfrac{d_u-1}{d_u}\Delta_R^2$, and the privacy losses add up along the root-to-leaf path of the leaf that changes.

\paragraph{Histograms}
An important special case is when each vector is a histogram.
Suppose each data point has a leaf and a bucket in a finite set~$B$, let $\bx_v \in \R^B$ be the histogram of the data points at leaf~$v$, and, as before, let datasets be neighboring if one is obtained from the other by adding or removing one data point.
Neighboring leaf vectors then differ by $\pm e_b$ for a bucket~$b$, so $\Delta_R = \|R\|_{1 \rightarrow 2}$, the largest norm of a column of~$R$.
Releasing the histogram itself at every node, $W=R=L=I$, amounts to running the scalar construction independently for each bucket.

\paragraph{Lower bounds}
For histograms on complete trees, where each node at level~$\ell$ has degree~$d_\ell$, the mechanism is optimal among Gaussian factorization mechanisms.
Recall that the mechanism answers the workload $Q \otimes W$.
By a result of Lee, Shraibman, and \v{S}palek~\citep[Theorem~17]{Lee2008}, the~$\gamma_2$ factorization norm is multiplicative under Kronecker products, that is, $\gamma_2(Q \otimes W) = \gamma_2(Q)\gamma_2(W)$, as~$Q$ and~$W$ are real matrices.
By \Cref{lem:gamma2-lower-bound}, every~$\rho$-zCDP factorization mechanism answering all node-query pairs must incur maximum variance at least $\tfrac{\gamma_2(Q \otimes W)^2}{2\rho} = \tfrac{\gamma_2(Q)^2 \gamma_2(W)^2}{2\rho}$.
For a complete tree of height~$h$, \Cref{thm:lower-bound} establishes $\gamma_2(Q)^2 = 1 + \sum_{\ell=1}^h \tfrac{d_\ell -1}{d_\ell+1}$.
This lower bound is attained by our mechanism.
Choose any~$\gamma_2$-optimal factorization $W = LR$, normalized such that $\|R\|_{1 \to 2}=1$ and $\| L \|_{2 \to \infty} = \gamma_2(W)$,
and run the mechanism with target variance $V = \tfrac{1}{2\rho}\left( 1 + \sum_{\ell=1}^h \tfrac{d_\ell - 1}{d_\ell + 1} \right)$.
By \Cref{lem:multi-level-vector} it satisfies~$\rho$-zCDP, and its maximum variance is at most $V\gamma_2(W)^2 = \tfrac{\gamma_2(Q)^2\gamma_2(W)^2}{2\rho}$, matching the lower bound.

\section{Conclusion}\label{sec:conclusion}
We have shown that top-down release with suitably calibrated Gaussian noise is optimal among factorization mechanisms for complete trees.
For other hierarchies, our technique does not always match the error of the optimal factorization mechanism. 
In particular, consider the extreme case of an entirely unbalanced binary tree. 
The workload implied by this tree can be released with low error using a factorization for prefix queries (e.g.,~\cite{DharangutteGGW25,lebeda2025weightedfourierfactorizationsoptimal}).
For fixed~$\rho$, such factorizations have maximum variance just $\Theta(\log^2(h)/\rho)$, compared to $(1 + h/3)/(2\rho)$ for our technique. 
However, our approach has some advantages over such techniques. Most notably, we support adaptively exploring the hierarchy in a top-down order, which is necessary when the structure depends on prior queries, e.g., when building decision trees. 
General factorizations are also typically much slower to compute. 
In settings where the full hierarchy is known a priori, optimizing for that specific hierarchy can be preferable, especially if the hierarchy is unbalanced.

\section*{Use of AI tools}
As a starting point for this paper, we used AI tools to numerically find optimal factorizations for small problem instances.
This led to an initial human-made mechanism based on adding noise in the Fourier basis in the recursive step.
Aiming to simplify the mechanism, working with an AI tool, we then obtained a faster and somewhat simpler mechanism using a Helmert basis.
The final, simple mechanism was obtained by the authors who sought a simpler and more symmetric mechanism.
OpenAI Codex and Claude Fable 5 were used to draft and revise portions of the exposition, including LaTeX text and mathematical explanations. 
All AI-generated content was reviewed and edited by the authors, who take responsibility for the contents.

\newpage

\bibliographystyle{plainnat}
\bibliography{references}

@inproceedings{DawsonGK0KLMMNS23,
  author       = {Matthew Dawson and
                  Badih Ghazi and
                  Pritish Kamath and
                  Kapil Kumar and
                  Ravi Kumar and
                  Bo Luan and
                  Pasin Manurangsi and
                  Nishanth Mundru and
                  Harikesh Nair and
                  Adam Sealfon and
                  Shengyu Zhu},
  title        = {Optimizing Hierarchical Queries for the Attribution Reporting {API}},
  booktitle    = {AdKDD@KDD},
  series       = {{CEUR} Workshop Proceedings},
  volume       = {3556},
  publisher    = {CEUR-WS.org},
  year         = {2023}
}

@article{Dong22-GDP,
  title={Gaussian differential privacy},
  author={Dong, Jinshuo and Roth, Aaron and Su, Weijie J},
  journal={Journal of the Royal Statistical Society: Series B (Statistical Methodology)},
  volume={84},
  number={1},
  pages={3--37},
  year={2022},
  publisher={Wiley Online Library},
  doi = {10.1111/rssb.12454}
}

@article{QardajiYL13,
  author       = {Wahbeh H. Qardaji and
                  Weining Yang and
                  Ninghui Li},
  title        = {Understanding Hierarchical Methods for Differentially Private Histograms},
  journal      = {Proc. {VLDB} Endow.},
  volume       = {6},
  number       = {14},
  pages        = {1954--1965},
  year         = {2013},
  doi = {10.14778/2556549.2556576}
}

@article{HayRMS10,
  author       = {Michael Hay and
                  Vibhor Rastogi and
                  Gerome Miklau and
                  Dan Suciu},
  title        = {Boosting the Accuracy of Differentially Private Histograms Through Consistency},
  journal      = {Proc. {VLDB} Endow.},
  volume       = {3},
  number       = {1--2},
  pages        = {1021--1032},
  year         = {2010},
  doi = {10.14778/1920841.1920970}
}

@article{BoninsegnaSilvestri24,
  author       = {Fabrizio Boninsegna and
                  Francesco Silvestri},
  title        = {Differentially Private Release of Hierarchical Origin/Destination Data with a {TopDown} Approach},
  journal      = {Proceedings on Privacy Enhancing Technologies},
  volume       = {2025},
  number       = {3},
  pages        = {29--43},
  year         = {2025},
  doi          = {10.56553/popets-2025-0087}
}

@article{ghazi2026denoisingcensussuccinctblock,
  author       = {Badih Ghazi and
                  Pritish Kamath and
                  Ravi Kumar and
                  Pasin Manurangsi and
                  Adam Sealfon},
  title        = {Denoising the {US} {Census}: Succinct Block Hierarchical Regression},
  journal      = {Science},
  volume       = {394},
  number       = {6824},
  pages        = {686--692},
  year         = {2026},
  doi          = {10.1126/science.aej1765}
}

@article{xiao2025residualplannerscalablematrixmechanism,
  author       = {Yingtai Xiao and
                  Guanlin He and
                  Levent Toksoz and
                  Zeyu Ding and
                  Danfeng Zhang and
                  Daniel Kifer},
  title        = {{ResidualPlanner+}: A Scalable Matrix Mechanism for Marginals and Beyond},
  journal      = {The {VLDB} Journal},
  volume       = {35},
  number       = {5},
  year         = {2026},
  doi          = {10.1007/s00778-026-00981-9}
}

@article{cumingsmenon2025squaresestimationhierarchicaldata,
  author       = {Ryan Cumings-Menon and
                  Pavel Zhuravlev},
  title        = {Least Squares Estimation For Hierarchical Data},
  journal      = {CoRR},
  volume       = {abs/2404.13164},
  year         = {2025},
  url          = {https://arxiv.org/abs/2404.13164}
}

@article{honaker2015efficient,
  title={Efficient use of differentially private binary trees},
  author={Honaker, James},
  journal={Theory and Practice of Differential Privacy (TPDP 2015), London, UK},
  volume={2},
  pages={26--27},
  year={2015}
}

@article{lebeda2025weightedfourierfactorizationsoptimal,
  author       = {Christian Janos Lebeda and
                  Aleksandar Nikolov and
                  Haohua Tang},
  title        = {Weighted {F}ourier Factorizations: {O}ptimal {G}aussian Noise for Differentially Private Marginal and Product Queries},
  journal      = {Proceedings of the {ACM} on Management of Data},
  volume       = {4},
  number       = {2},
  pages        = {1--23},
  year         = {2026},
  doi          = {10.1145/3801919}
}

@article{xiao2011wavelet,
  author       = {Xiaokui Xiao and
                  Guozhang Wang and
                  Johannes Gehrke},
  title        = {Differential Privacy via Wavelet Transforms},
  journal      = {{IEEE} Trans. Knowl. Data Eng.},
  volume       = {23},
  number       = {8},
  pages        = {1200--1214},
  year         = {2011},
  url          = {https://doi.org/10.1109/TKDE.2010.247},
  doi          = {10.1109/TKDE.2010.247},
  note         = {Preliminary version in ICDE 2010, pp. 225--236},
  bibsource    = {dblp computer science bibliography, https://dblp.org}
}

@inproceedings{li2010matrixmechanism,
  title        = {Optimizing Linear Counting Queries Under Differential Privacy},
  author       = {Li, Chao and Hay, Michael and Rastogi, Vibhor and Miklau, Gerome and McGregor, Andrew},
  booktitle    = {Proceedings of the Twenty-Ninth {ACM} {SIGMOD-SIGACT-SIGART} Symposium on Principles of Database Systems ({PODS})},
  pages        = {123--134},
  publisher    = {{ACM}},
  address      = {New York, NY, USA},
  year         = {2010},
  doi          = {10.1145/1807085.1807104}
}

@inproceedings{bun2016concentrated,
  title        = {Concentrated Differential Privacy: Simplifications, Extensions, and Lower Bounds},
  author       = {Bun, Mark and Steinke, Thomas},
  booktitle    = {Theory of Cryptography Conference ({TCC})},
  series       = {Lecture Notes in Computer Science},
  pages        = {635--658},
  publisher    = {Springer},
  address      = {Berlin, Heidelberg},
  year         = {2016},
  doi          = {10.1007/978-3-662-53641-4_24}
}

@inproceedings{EdmondsNU20,
  author       = {Alexander Edmonds and
                  Aleksandar Nikolov and
                  Jonathan R. Ullman},
  title        = {The Power of Factorization Mechanisms in Local and Central Differential Privacy},
  booktitle    = {Proceedings of the 52nd Annual {ACM} {SIGACT} Symposium on Theory of Computing ({STOC})},
  pages        = {425--438},
  publisher    = {{ACM}},
  address      = {New York, NY, USA},
  year         = {2020},
  doi          = {10.1145/3357713.3384297}
}

@inproceedings{DharangutteGGW25,
  author       = {Prathamesh Dharangutte and
                  Jie Gao and
                  Ruobin Gong and
                  Guanyang Wang},
  editor       = {Yingzhen Li and
                  Stephan Mandt and
                  Shipra Agrawal and
                  Mohammad Emtiyaz Khan},
  title        = {Differentially Private Range Queries with Correlated Input Perturbation},
  booktitle    = {International Conference on Artificial Intelligence and Statistics,
                  {AISTATS} 2025, Mai Khao, Thailand, 3-5 May 2025},
  series       = {Proceedings of Machine Learning Research},
  volume       = {258},
  pages        = {1504--1512},
  publisher    = {{PMLR}},
  year         = {2025},
  url          = {https://proceedings.mlr.press/v258/dharangutte25a.html},
  bibsource    = {dblp computer science bibliography, https://dblp.org}
}

@article{abowd2022topdown,
  author = {John M. Abowd and Robert Ashmead and Ryan Cumings-Menon and
            Simson Garfinkel and Micah Heineck and Christine Heiss and
            Robert Johns and Daniel Kifer and Philip Leclerc and
            Ashwin Machanavajjhala and Brett Moran and William Sexton and
            Matthew Spence and Pavel Zhuravlev},
  title = {The 2020 {Census} Disclosure Avoidance System {TopDown} Algorithm},
  journal = {Harvard Data Science Review},
  number = {Special Issue 2},
  year = {2022},
  doi = {10.1162/99608f92.529e3cb9},
  url = {https://hdsr.mitpress.mit.edu/pub/7evz361i}
}

@article{SuSW24,
  author       = {Buxin Su and
                  Weijie J. Su and
                  Chendi Wang},
  title        = {The 2020 {US} Decennial {Census} Is More Private Than You (Might) Think},
  journal      = {Proceedings of the National Academy of Sciences},
  volume       = {122},
  number       = {45},
  year         = {2025},
  doi          = {10.1073/pnas.2500337122}
}

@book{Tille06,
  author       = {Yves Till{\'e}},
  title        = {Sampling Algorithms},
  series       = {Springer Series in Statistics},
  publisher    = {Springer},
  address      = {New York},
  year         = {2006},
  doi = {10.1007/0-387-34240-0}
}

@article{Cox87,
  author       = {Lawrence H. Cox},
  title        = {A Constructive Procedure for Unbiased Controlled Rounding},
  journal      = {Journal of the American Statistical Association},
  volume       = {82},
  number       = {398},
  pages        = {520--524},
  year         = {1987},
  doi = {10.1080/01621459.1987.10478456}
}

@inproceedings{Lee2008,
  author       = {Troy Lee and Adi Shraibman and Robert {\v{S}}palek},
  title        = {A Direct Product Theorem for Discrepancy},
  booktitle    = {23rd Annual {IEEE} Conference on Computational Complexity ({CCC})},
  pages        = {71--80},
  publisher    = {{IEEE}},
  year         = {2008},
  doi          = {10.1109/CCC.2008.25}
}

@inproceedings{DworkMNS06,
  author        = {Dwork, Cynthia and McSherry, Frank and Nissim, Kobbi and Smith, Adam},
  title         = {Calibrating Noise to Sensitivity in Private Data Analysis},
  booktitle     = {Proceedings of the 3rd Conference on Theory of Cryptography},
  series        = {TCC '06},
  year          = {2006},
  pages         = {265--284},
  publisher     = {Springer},
  address       = {Berlin, Heidelberg},
  doi = {10.1007/11681878_14}
}

@article{Madow49,
  author       = {William G. Madow},
  title        = {On the Theory of Systematic Sampling, {II}},
  journal      = {The Annals of Mathematical Statistics},
  volume       = {20},
  number       = {3},
  pages        = {333--354},
  year         = {1949},
  doi          = {10.1214/aoms/1177729988}
}

@article{Canonne_Kamath_Steinke_2022, 
title={The Discrete Gaussian for Differential Privacy}, volume={12}, 
url={https://journalprivacyconfidentiality.org/index.php/jpc/article/view/784}, 
DOI={10.29012/jpc.784},  
number={1}, 
journal={Journal of Privacy and Confidentiality}, 
author={Canonne, Clement and Kamath, Gautam and Steinke, Thomas}, 
year={2022}, month={Jul.} 
}

\appendix

\section{Comparison with projecting node measurements}\label{app:comparison}
A common alternative adds independent noise to every node count (Laplace noise in \citet{HayRMS10} and \citet{honaker2015efficient}, discrete Gaussian noise in BlueDown~\cite{ghazi2026denoisingcensussuccinctblock}) and then computes the consistent least-squares estimate, weighted by the inverse noise variances when these differ. This gives the best linear unbiased estimate for these measurements.
These works account for the privacy loss on the noisy measurements and treat the projection as post-processing.
For this method it makes no difference whether the privacy loss is accounted for before or after the projection.
Write the measurements as $y=Ax+Z$, where~$x$ is the vector of leaf counts, $A$ maps leaf counts to node counts, and~$Z$ is the Gaussian noise, and let~$\hat{x}$ be the projected estimate.
Then~$y$ is determined by the pair $(\hat{x},\,y-A\hat{x})$, and the residual $y-A\hat{x}$ is independent of~$\hat{x}$ with a distribution that does not depend on~$x$. Since the R\'enyi divergence is additive over independent components, the divergence between the outputs on neighboring datasets is the same for~$y$ as for~$\hat{x}$.
In other words, the component discarded by the projection is pure noise.
In \textsc{ReleaseChildren}, by contrast, the discarded component is the noisy sum of the child counts, which carries information about the parent count and is replaced by the already released parent estimate. This is why accounting for the released estimates rather than the noisy counts gives a smaller privacy loss (\Cref{sec:two-level-hierarchy}).

With the same noise variance at every node of a complete binary tree with~$h$ levels below the root, the~$\ell_2$-sensitivity is $\sqrt{h+1}$, so~$\rho$-zCDP requires noise variance $(h+1)/(2\rho)$.
Projection multiplies the variances by the diagonal entries of the projection matrix, the largest of which is attained at the leaves and equals
\[
p_h=\sum_{\ell=2}^{h}\frac{1}{2^\ell-1}+\frac{2}{2^{h+1}-1}.
\]
The sequence $p_1=\frac23,\ p_2=\frac{13}{21},\ p_3=\frac{64}{105},\dots$ decreases to $\sum_{\ell\ge2}\frac{1}{2^\ell-1}\approx 0.6067$, the Erd\H{o}s--Borwein constant minus~$1$.
The maximum variance after projection is therefore $p_h(h+1)/(2\rho)$, compared with $(1+\frac h3)/(2\rho)$ for our mechanism, a ratio of $3(h+1)p_h/(h+3)$.
The ratio is~$1$ for $h=1$, where the two methods coincide, about~$1.5$ for $h=9$, and approaches $3\cdot0.6067\approx1.82$ as~$h$ grows. For complete ternary and quaternary trees we find numerically that it approaches about~$1.46$ and~$1.32$.

Uniform noise is not the only option, and the noise levels of the node measurements can be optimized, as in the 2020 Census, where they are set per geographic level and query.
A suitable choice reproduces our mechanism exactly.

\begin{proposition}\label{prop:gls-equivalence}
For a node~$v$ with parent~$w$, let $p_v=\frac{d_w}{d_w+1}-\frac{1}{d_v+1}$, where the first term is replaced by~$1$ if~$v$ is the root and the second term is omitted if~$v$ is a leaf.
Measuring every node~$v$ with independent Gaussian noise of variance $V/p_v$ (omitting nodes with $p_v=0$) and computing the generalized least-squares consistent estimate yields the same output distribution as \textup{\textsc{RecursiveProjection}} with target variance~$V$.
\end{proposition}

\begin{proof}[Proof sketch]
Let~$a_v$ be the indicator vector, over the leaves, of the subtree of~$v$.
By the proof of \Cref{lemma:recursive-step}, \textsc{RecursiveProjection} releases the root count with noise of variance~$V$ and, at each internal node~$u$, the centered child counts~$P_uA_ux$ with noise of covariance $\frac{d_u+1}{d_u}VP_u$, where the rows of~$A_u$ are the vectors~$a_v$ of the children of~$u$.
These measurements determine~$x$, so the released estimates are their generalized least-squares estimate, whose covariance is the inverse of the information matrix $\frac1V\bigl(a_ra_r^\top+\sum_u\frac{d_u}{d_u+1}A_u^\top P_uA_u\bigr)$.
Using $A_u^\top P_uA_u=\sum_{v\text{ child of }u}a_va_v^\top-\frac{1}{d_u}a_ua_u^\top$ and collecting terms gives $\frac1V\sum_vp_va_va_v^\top$, which is the information matrix of the independent node measurements in the proposition.
Both outputs are unbiased Gaussians with the same covariance.
\end{proof}

The privacy loss of the node measurements along a root-to-leaf path~$P$ is $\frac{1}{2V}\sum_{v\in P}p_v$, which telescopes to the bound of \Cref{lem:path-bound}, in agreement with the fact that the two outputs have the same distribution.
The second stage of BlueDown, which enforces non-negativity and integrality, changes its output further.

\section{Details for the lower bound}\label{app:lower-bound-proof}
This appendix contains the proof of \Cref{lem:marginal-tree-lower-bound}.

\begin{proof}[Proof of \Cref{lem:marginal-tree-lower-bound}]
    We start by rearranging the general equation from \Cref{thm:general-marginals-lower-bound} to a more convenient form for our particular marginal workload. 
    We rely on the following observations about the workload. 
    Recall that $\mathcal{S} = \{\emptyset,\{1\}, \{1,2\},\dots,\{1,2,\dots,h\}\}$ and that the collection $\mathcal{S}_{\downarrow}$ contains all sets of attributes that are a subset of at least one $S \in \mathcal{S}$. 
    Here $\mathcal{S}_{\downarrow}$ contains all possible subsets of attributes since~$\mathcal{S}$ contains $\{1,2,\dots,h\}$. 
    The $\prod_{j \in R}(d_j-1)$ term counts the number of assignments of~$R$ excluding those where some attributes are assigned to the~$0$ value. 
    Instead of summing over sets in $\mathcal{S}_{\downarrow}$ we will sum over all assignments directly.
    Denote the set of all assignments as $U := \prod_{i \in [h]} \{0,\dots,d_i - 1\}$ and let $\text{supp}(a) = \{j \in [h] : a_j \neq 0\}$ denote the set of non-zero attributes for assignment $a \in U$. Then we have 
    \[
        \sum_{R \in \mathcal{S}_{\downarrow}}\left(\prod_{j \in R}(d_j-1)\right)\sqrt{\sum_{\substack{S\in \mathcal{S}\\S\supseteq R}}\frac{p(S)}{|U_S|^2}} = \sum_{a \in U} \sqrt{\sum_{\substack{S\in \mathcal{S}\\S\supseteq \text{supp}(a)}}\frac{p(S)}{|U_S|^2}} \enspace .
    \]

    Notice that for our workload the condition $S \supseteq \text{supp}(a)$ depends only on the maximum elements of~$S$ and $\text{supp}(a)$. 
    In particular, the condition is equivalent to $\vert S\vert \geq \max(\text{supp}(a))$ for any $S \in \mathcal{S}$.
    We can thus group the assignments based on the maximum non-zero attribute. 
    For convenience we define $D_m := \prod_{j=1}^m d_j$ and we say that $D_0 = 1$.
    The number of assignments~$a$ where $\max(\text{supp}(a)) = m$ is $(d_m - 1)D_{m-1}$ since there are $(d_m - 1)$ non-zero assignments of the~$m$th attribute and $D_{m-1}$ assignments to attributes~$1$ through $m - 1$.
    We treat the all-zeros assignment ($m = 0$) as a special case since~$d_0$ is undefined in our notation. 
    We thus have that

    \[
        \sum_{a \in U} \sqrt{\sum_{\substack{S\in \mathcal{S}\\S\supseteq \text{supp}(a)}}\frac{p(S)}{|U_S|^2}} = \sqrt{\sum_{S\in \mathcal{S}} \frac{p(S)}{|U_S|^2}} + \sum_{m=1}^{h} (d_m - 1)D_{m-1} \sqrt{\sum_{\substack{S\in \mathcal{S}\\\vert S \vert \geq m}} \frac{p(S)}{|U_S|^2}} \enspace .
    \]

    Next we simplify the expression $\sum_{\substack{S\in \mathcal{S}\\\vert S \vert \geq m}} \frac{p(S)}{|U_S|^2}$. There is exactly one~$S$ in~$\mathcal{S}$ of each size, and $\vert U_S \vert = D_{\vert S \vert}$, so that 
    $\sum_{\substack{S\in \mathcal{S}\\\vert S \vert \geq m}} \frac{p(S)}{|U_S|^2} = \sum_{k=m}^{h} \frac{p_k}{D_k^2}$.
    For any $1 \leq k \leq h-1$ we have
    \[
    \frac{p_k}{D_k^2} = \frac{1}{D_k^2}
    \left(
    \frac{Cd_k^2}{(d_k+1)^2}
    -
    \frac{C}{(d_{k+1}+1)^2}
    \right) =
    \frac C{D_{k-1}^2(d_k+1)^2}
    -
    \frac C{D_k^2(d_{k+1}+1)^2} \,,
    \]

    since $D_k = d_kD_{k-1}$. Similarly, we have $p_{h}/D_{h}^2 = C/(D_{h-1}^2(d_{h}+1)^2)$. This gives us a telescoping sum for $1 \leq m \leq h$
    
    \begin{align*}
        \sum_{k = m}^{h} \frac{p_k}{D_k^2} &= \frac C{D_{m-1}^2(d_m+1)^2}
    -
    \frac C{D_m^2(d_{m+1}+1)^2}
    +
    \frac C{D_m^2(d_{m+1}+1)^2}
    -\cdots
    +
    \frac C{D_{h-1}^2(d_{h}+1)^2} 
    \\ &=
    \frac C{D_{m-1}^2(d_m+1)^2} \,.
    \end{align*}
    
    For the special case $m = 0$ we have 
    
    \[
    \sum_{k = 0}^{h} \frac{p_k}{D_k^2}
    =
    C - \frac C{(d_1+1)^2} + \sum_{k = 1}^{h} \frac{p_k}{D_k^2} = C \,.
    \]
    
    Putting it all together, we have that 
    
    \begin{align*}
        \sqrt{\sum_{S\in \mathcal{S}} \frac{p(S)}{|U_S|^2}} + \sum_{m=1}^{h} (d_m - 1)D_{m-1} \sqrt{\sum_{\substack{S\in \mathcal{S}\\\vert S \vert \geq m}} \frac{p(S)}{|U_S|^2}}
        & = \sqrt{\sum_{k=0}^{h} \frac{p_k}{D_k^2}} + \sum_{m=1}^{h} (d_m - 1)D_{m-1} \sqrt{\sum_{k=m}^{h} \frac{p_k}{D_k^2}} \\
        & = \sqrt{C} + \sum_{m=1}^{h} (d_m - 1)D_{m-1} \frac{\sqrt{C}}{D_{m-1}(d_m + 1)} \\
        & = \sqrt{C} \left( 1 + \sum_{m=1}^{h} \frac{d_m - 1}{d_m + 1} \right) \\
        & = \sqrt{ 1 + \sum_{m=1}^{h} \frac{d_m - 1}{d_m + 1} } \,.
    \end{align*}
\end{proof}

\section{Optimizing maximum weighted variance} \label{app:max-weighted}

Suppose the target variance is allowed to depend on the node, for example to be smaller at higher levels of the hierarchy.
The recursive step extends directly by choosing the noise variance~$\tau^2$ according to the parent's variance and the children's target.

\begin{lemma}\label{lemma:weighted-step}
Let $v_1,\dots,v_{d_u}$ be the children of a non-leaf node~$u$, let~$\hat{s}$ be an unbiased estimate of~$x_u$ with variance~$V_u$, and let $V'>V_u/d_u^2$.
Then \textup{\textsc{ReleaseChildren}}$(u,\hat{s},\tau^2)$ with $\tau^2=\frac{d_u^2V'-V_u}{d_u(d_u-1)}$ releases consistent, unbiased estimates with $\operatorname{Var}(\hat{x}_{v_i})=V'$ for all~$i$, and conditioned on~$\hat{s}$ it satisfies~$\rho_0$-zCDP with
\[
\rho_0=\frac{1-1/d_u}{2\tau^2}=\frac{(d_u-1)^2}{2\,(d_u^2V'-V_u)}.
\]
\end{lemma}

\begin{proof}
As in the proof of \Cref{lemma:recursive-step}, $\operatorname{Var}(\hat{x}_{v_i})=V_u/d_u^2+(1-1/d_u)\tau^2=V'$, and the privacy loss is $(1-1/d_u)/(2\tau^2)$.
\end{proof}

For $V'=V_u=V$ this is \Cref{lemma:recursive-step}.
For $V_u=d_uV'$ we have $\tau^2=V'$ and the sibling estimates are uncorrelated: if~$\hat{s}$ is the count of~$u$ released with noise of variance~$V_u$, the estimates have the same distribution, and the same total privacy loss~$\frac{1}{2V'}$, as adding independent noise of variance~$V'$ to each child count and summing.
The condition $V'>V_u/d_u^2$ reflects that a child inherits a $1/d_u$ share of the parent's noise. As~$V'$ approaches $V_u/d_u^2$, the fresh noise vanishes and the privacy loss tends to infinity.
\Cref{fig:weighted-algorithm} shows the resulting top-down release for a weight $w_u>0$ per non-leaf node~$u$, which weights the variance of the children of~$u$, while the variance of the root is weighted by~$1$: the root is released with variance~$V$ and the children of~$u$ with variance $V/w_u$, so that~$V$ is the maximum weighted variance.

\begin{figure}[t]
\centering
\begin{minipage}{0.85\linewidth}
\begin{algorithmic}[1]
\Require tree~$T$ with root~$r$ in which every non-leaf node has at least two children, true counts~$x_u$ for every node~$u$ as in \Cref{fig:recursive-algorithm}, a variance $V>0$, and weights $w_u>0$ for every non-leaf node~$u$, with $w_r<d_r^2$ and $w_v<d_v^2w_u$ for every non-leaf child~$v$ of~$u$
\Ensure consistent, unbiased estimates~$\hat{x}_u$ with $\operatorname{Var}(\hat{x}_r)=V$ and $\operatorname{Var}(\hat{x}_v)=V/w_u$ for every child~$v$ of a non-leaf node~$u$
\State $\hat{x}_r \gets x_r + Z$, where $Z\sim\mathcal N(0,V)$; \Release $\hat{x}_r$
\State \Call{RecursiveProjectionWeighted}{$r,\hat{x}_r,V$}
\Statex
\Procedure{RecursiveProjectionWeighted}{$u,\hat{s},V_u$} \Comment{$V_u=\operatorname{Var}(\hat{s})$}
  \If{$u$ is not a leaf}
    \State \Call{ReleaseChildren}{$u,\hat{s},\frac{d_u^2V/w_u-V_u}{d_u(d_u-1)}$} \Comment{$\operatorname{Var}(\hat{x}_v)=V/w_u$ by \Cref{lemma:weighted-step}}
    \For{each child~$v$ of~$u$}
      \State \Call{RecursiveProjectionWeighted}{$v,\hat{x}_v,V/w_u$}
    \EndFor
  \EndIf
\EndProcedure
\end{algorithmic}
\end{minipage}
\caption{Release of hierarchical counts with maximum weighted variance~$V$, where the weight~$w_u$ of a non-leaf node~$u$ applies to the variance of its children and the variance of the root has weight~$1$, using \textsc{ReleaseChildren} from \Cref{fig:recursive-algorithm}. For complete trees with level-dependent weights, \Cref{lemma:weighted-hull} gives the privacy loss as a function of~$V$.}
\label{fig:weighted-algorithm}
\end{figure}

Consider a complete tree, with levels numbered from~$0$ at the root in this appendix, in which every node at level $\ell-1$ has~$d_\ell$ children, for $\ell=1,\dots,h$, and level variances $V_0,\dots,V_h$ with $d_\ell^2V_\ell>V_{\ell-1}$.
\textsc{RecursiveProjectionWeighted} with $V=V_0$ and weights $w_u=V_0/V_\ell$ for the nodes at level $\ell-1$ releases every node at level~$\ell$ with variance~$V_\ell$, and by the argument of \Cref{lem:path-bound} it satisfies~$\rho$-zCDP with
\begin{equation}\label{eq:weighted-path-cost}
\rho=\frac{1}{2V_0}+\sum_{\ell=1}^{h}\frac{(d_\ell-1)^2}{2\,(d_\ell^2V_\ell-V_{\ell-1})}.
\end{equation}
We show that under a natural condition on the weights, the optimal variances are simply proportional to $1/w_\ell$.
The condition is that releasing the levels with variances $1/w_\ell$ is feasible, and that the total variance of the fresh noise injected at a level, summed over its nodes, does not decrease with depth.

\begin{lemma}\label{lemma:weighted-hull}
Let $w_0=1$ and $w_1,\dots,w_h>0$ with $w_\ell<d_\ell^2w_{\ell-1}$, and consider \textup{\textsc{RecursiveProjectionWeighted}} in \Cref{fig:weighted-algorithm} on a complete tree with weights $w_u=w_{\ell+1}$ for the nodes at level~$\ell$, so that it releases level~$\ell$ with variance $V/w_\ell$.
Let $\tau_0^2=1$ and let $\tau_\ell^2=\frac{d_\ell^2/w_\ell-1/w_{\ell-1}}{d_\ell(d_\ell-1)}$ be its noise variance at level $\ell-1$ for $V=1$, and suppose that $d_1\cdots d_\ell\,\tau_\ell^2$ is non-decreasing in~$\ell$.
Let
\[
\rho_w=\frac{1}{2}+\sum_{\ell=1}^{h}\frac{(d_\ell-1)^2}{2\,(d_\ell^2/w_\ell-1/w_{\ell-1})}
\]
be its privacy loss~\eqref{eq:weighted-path-cost} for $V=1$.
\begin{enumerate}
    \item Among all level variances with $\max_\ell w_\ell V_\ell\le1$, the privacy loss~\eqref{eq:weighted-path-cost} is minimized by $V_\ell=1/w_\ell$, that is, by \textup{\textsc{RecursiveProjectionWeighted}} with $V=1$, with minimum value~$\rho_w$.
    \item For every $\rho>0$, among all level variances with privacy loss at most~$\rho$, the maximum weighted variance $\max_\ell w_\ell V_\ell$ is minimized by $V_\ell=\rho_w/(\rho w_\ell)$, that is, by \textup{\textsc{RecursiveProjectionWeighted}} with $V=\rho_w/\rho$, with minimum value $\rho_w/\rho$.
\end{enumerate}
\end{lemma}

\begin{proof}
Let $D_\ell=d_1\cdots d_\ell$ be the number of nodes at level~$\ell$, with $D_0=1$ and $D_{-1}=0$, and write $u_\ell=D_\ell^2V_\ell$ and $U_\ell=D_\ell^2/w_\ell$, with $u_{-1}=U_{-1}=0$.
Since $d_\ell^2V_\ell-V_{\ell-1}=(u_\ell-u_{\ell-1})/D_{\ell-1}^2$, the privacy loss~\eqref{eq:weighted-path-cost} equals
\[
f(u)=\sum_{\ell=0}^h\frac{(D_\ell-D_{\ell-1})^2}{2\,(u_\ell-u_{\ell-1})},
\]
the condition $\max_\ell w_\ell V_\ell\le1$ reads $u_\ell\le U_\ell$ for all~$\ell$, and $\rho_w=f(U)$.
The slopes $\sigma_\ell=(U_\ell-U_{\ell-1})/(D_\ell-D_{\ell-1})$ satisfy $\sigma_0=1/w_0=\tau_0^2$ and, for~$\ell\ge1$, $\sigma_\ell=D_{\ell-1}\,\frac{d_\ell^2/w_\ell-1/w_{\ell-1}}{d_\ell-1}=D_\ell\tau_\ell^2$, so by assumption $\sigma_0\le\sigma_1\le\dots\le\sigma_h$, and all slopes are positive.

For part~1, let $u_\ell\le U_\ell$ for all~$\ell$.
By convexity of $b\mapsto a^2/(2b)$, we have $a^2/(2b)\ge a/\sigma-b/(2\sigma^2)$ for all $a,b,\sigma>0$, with equality if $b=\sigma a$.
Applying this to the~$\ell$th term of $f(u)$ with $\sigma=\sigma_\ell$ and summing gives
\[
f(u)\ \ge\ \sum_{\ell=0}^h\frac{D_\ell-D_{\ell-1}}{\sigma_\ell}-\sum_{\ell=0}^h u_\ell\Bigl(\frac{1}{2\sigma_\ell^2}-\frac{1}{2\sigma_{\ell+1}^2}\Bigr),
\]
where $1/\sigma_{h+1}=0$ and the second sum was rearranged using $u_{-1}=0$.
Its coefficients are non-negative since the slopes are non-decreasing, so replacing~$u_\ell$ by~$U_\ell$ can only decrease the right-hand side.
For $u=U$ every inequality above is an equality, so the resulting bound equals $f(U)=\rho_w$.

For part~2, note that $f(cu)=f(u)/c$ for $c>0$.
The variances in part~2 correspond to $u=(\rho_w/\rho)U$ and thus have privacy loss~$\rho$ and maximum weighted variance $\rho_w/\rho$.
Conversely, if variances~$V$ have privacy loss at most~$\rho$ and $\max_\ell w_\ell V_\ell=c$, then $u/c$ satisfies $u_\ell/c\le U_\ell$, so by part~1, $\rho_w\le f(u/c)=cf(u)\le c\rho$.
\end{proof}

For uniform weights $w_\ell=1$, we have $d_1\cdots d_\ell\,\tau_\ell^2=d_1\cdots d_{\ell-1}(d_\ell+1)$, which is non-decreasing in~$\ell$, so the condition holds for every complete tree, and~$\rho_w$ is the privacy loss of \Cref{lem:path-bound} for $V=1$.
For a~$d$-uniform tree and geometric weights $w_\ell=\gamma^\ell$, we have $d^\ell\tau_\ell^2=(d/\gamma)^\ell\,\frac{d^2-\gamma}{d(d-1)}$ for~$\ell\ge1$, so the condition holds if and only if $\gamma\le d$, and then $\rho_w=\frac12+\frac{(d-1)^2}{2(d^2-\gamma)}\sum_{\ell=1}^h\gamma^\ell$. For $\gamma<1$, where the weights decrease geometrically with depth, this is bounded independently of~$h$.
The condition fails, for example, when the weight of a level is small relative to both its neighbors.
If it fails, say $d_1\cdots d_\ell\,\tau_\ell^2<d_1\cdots d_{\ell-1}\,\tau_{\ell-1}^2$, then releasing level $\ell-1$ with a smaller variance strictly reduces the privacy loss: the proof shows more generally that the optimal variances are $V_\ell=\hat u_\ell/D_\ell^2$, where $D_\ell=d_1\cdots d_\ell$ and $\hat u$ is the lower convex hull of the points $(0,0)$ and $(D_\ell,D_\ell^2/w_\ell)$ evaluated at~$D_\ell$, and that each hull segment between vertices $\ell_1<\ell_2$ contributes $\frac{(D-1)^2}{2(D^2/w_{\ell_2}-1/w_{\ell_1})}$ with $D=D_{\ell_2}/D_{\ell_1}$ to the privacy loss, as if the levels in between were absent.
For instance, if $w_1=\dots=w_{h-1}=0$, so that only the root and the leaves are constrained, and $w_h\ge d_1\cdots d_h$, the hull is a single segment, giving $\rho_w=w_h/2$ and $V_\ell=d_{\ell+1}\cdots d_h/w_h$, which is the mechanism that adds independent noise to the leaves and sums.
For general trees, the privacy loss is the maximum over root-to-leaf paths of a sum of reciprocals of positive affine functions of the node variances, which is convex, so the variances can be found by convex optimization.
We do not know whether the top-down construction is optimal among factorization mechanisms for non-uniform targets. It is optimal for uniform targets by \Cref{sec:lower-bound}, and when only the leaves are constrained.
The same calibration extends to the vector setting of \Cref{sec:general-workload}, where choosing the noise covariance at each level subject to per-query variance targets is a convex program.

\section{Additional pseudocode and proofs}\label{app:pseudocode}
This appendix contains pseudocode for the centered implementation of \textsc{ReleaseChildren}, which is used in the proof of \Cref{lemma:recursive-step}, and the proof of \Cref{lemma:rounding}.

\begin{figure}[ht]
\centering
\begin{minipage}{0.85\linewidth}
\begin{algorithmic}[1]
\Procedure{ReleaseChildrenCentered}{$u,\hat{s},\tau^2$}
  \State let $v_1,\dots,v_{d_u}$ be the children of~$u$, and let $s=\sum_{i=1}^{d_u} x_{v_i}$
  \For{$i=1,\dots,d_u$}
    \State $\tilde{c}_{v_i} \gets x_{v_i} - s/d_u + Z_{v_i}$, where $Z_{v_i}\sim\mathcal N(0,\tau^2)$
  \EndFor
  \State $\bar{c} \gets \frac1{d_u}\sum_{i=1}^{d_u} \tilde{c}_{v_i}$
  \For{$i=1,\dots,d_u$}
    \State $\hat{x}_{v_i} \gets \hat{s}/d_u + \tilde{c}_{v_i} - \bar{c}$; \Release $\hat{x}_{v_i}$
  \EndFor
\EndProcedure
\end{algorithmic}
\end{minipage}
\caption{An alternative implementation of \textsc{ReleaseChildren} that adds noise directly to the centered counts $x_{v_i}-s/d_u$. Run with the same noise, it releases the same estimates as \textsc{ReleaseChildren} in \Cref{fig:recursive-algorithm}. It is used in the privacy proof of \Cref{lemma:recursive-step}.}
\label{fig:centered-algorithm}
\end{figure}

\begin{proof}[Proof of \Cref{lemma:rounding}]
Recall that~$1[P]$ is~$1$ if the predicate~$P$ is true and~$0$ otherwise.
Let~$f_u$ be as in \Cref{fig:rounding-algorithm}, and for a non-leaf~$u$ with children $v_1,\dots,v_{d_u}$ let $S_i=f_{v_1}+\dots+f_{v_i}$ and $F_u=S_{d_u}$.
Since $\hat{x}_u=\sum_i\hat{x}_{v_i}$, we have $\lfloor\hat{x}_u\rfloor=\sum_i\lfloor\hat{x}_{v_i}\rfloor+\lfloor F_u\rfloor$ and $f_u=F_u-\lfloor F_u\rfloor$.
That $z_u\in\{\lfloor\hat{x}_u\rfloor,\lceil\hat{x}_u\rceil\}$ is immediate.
By induction over the recursion, the value~$U$ passed to \textsc{RoundTopDown}$(u,U)$ is uniformly distributed on $[0,1)$ and satisfies $z_u=\lfloor\hat{x}_u\rfloor+1[U<f_u]$: this holds at the root, and for the child~$v_i$ of~$u$ the value $U_{v_i}=(U-S_{i-1})-\lfloor U-S_{i-1}\rfloor$ is uniform on $[0,1)$ since $S_{i-1}$ does not depend on~$U$, while $z_{v_i}=\lfloor\hat{x}_{v_i}\rfloor+1[U_{v_i}<f_{v_i}]$ by construction.
Hence $\E[z_u]=\lfloor\hat{x}_u\rfloor+\Pr[U<f_u]=\hat{x}_u$ for every node~$u$.
For consistency, note that $U_{v_i}<f_{v_i}$ holds if and only if the interval $[S_{i-1},S_i)$ contains a point of $U+\mathbb Z$.
These intervals partition $[0,F_u)$ and each has length less than one, so the number of children rounded up equals the number of points of $U+\mathbb Z$ in $[0,F_u)$, which is $\lceil F_u-U\rceil=\lfloor F_u\rfloor+1[U<f_u]$.
Therefore $\sum_iz_{v_i}=\sum_i\lfloor\hat{x}_{v_i}\rfloor+\lfloor F_u\rfloor+1[U<f_u]=\lfloor\hat{x}_u\rfloor+1[U<f_u]=z_u$.
The running time is clear.

Regarding precision, the algorithm uses the values only through comparisons of the form $U_{v}<f_{v}$, one for each node~$v$.
Since~$U_{v}$ is uniformly distributed on $[0,1)$, such a comparison is determined by the~$t$ most significant bits of~$U_{v}$ and~$f_{v}$, except with probability $2^{-t}$.
By a union bound, if the tree has~$N$ nodes then $t=\lceil\log_2(N/\beta)\rceil$ bits suffice for all comparisons with probability at least $1-\beta$.
\end{proof}

\section{Details for linear query workloads}\label{app:vector-details}
This appendix contains the pseudocode for the mechanism of \Cref{sec:general-workload} and the proofs of \Cref{lem:vector-recursive-step,lem:multi-level-vector}.

\begin{figure}[ht]
\centering
\begin{minipage}{0.90\linewidth}
\begin{algorithmic}[1]
\Require tree~$T$ with root~$r$, a factorization $W = LR$, target variance~$V$, and vectors~$\bx_u$ for every node~$u$, where $\bx_u = \sum_{v \text{ child of } u} \bx_v$ for every non-leaf~$u$
\Ensure consistent, unbiased estimates~$\estZ_u$ of~$W\bx_u$ with $Cov\left(\estZ_u \right) = V LL^T$ for every node~$u$
\State $\estZ_r \gets L(R\bx_r + \boldsymbol{\nu}_r) = W\bx_r + L\boldsymbol{\nu}_r$, where $\boldsymbol{\nu}_r \sim \mathcal{N}(0, V I_k)$; \Release $\estZ_r$
\State \Call{VectorRecursiveProjection}{$r,\estZ_r$}
\Statex
\Procedure{VectorReleaseChildren}{$u,\estS, \tau^2$}
    \State let $v_1, \dots, v_{d_u}$ be the children of~$u$
    \For{$i = 1, \dots, d_u$}
        \State $\mathbf{y}_{v_i} \gets L(R\bx_{v_i} + \boldsymbol{\nu}_{v_i}) = W\bx_{v_i} + L\boldsymbol{\nu}_{v_i}$, where $\boldsymbol{\nu}_{v_i} \sim \mathcal{N}(0, \tau^2 I_k)$
    \EndFor
    \State $\mathbf{p} \gets \tfrac{1}{d_u} \left( \estS - \sum_{i=1}^{d_u} \mathbf{y}_{v_i} \right)$
    \For{$i = 1, \dots, d_u$}
        \State $\estZ_{v_i} \gets \mathbf{y}_{v_i} + \mathbf{p}$; \Release $\estZ_{v_i}$ \Comment{now $\sum_{i}\estZ_{v_i} = \estS$}
    \EndFor
\EndProcedure
\Statex
\Procedure{VectorRecursiveProjection}{$u, \estS$}
    \If{$u$ is not a leaf}
        \State \Call{VectorReleaseChildren}{$u, \estS, \tfrac{d_u+1}{d_u}V$} \Comment{releases~$\estZ_v$ for each child~$v$ of~$u$}
        \For{each child~$v$ of~$u$}
            \State \Call{VectorRecursiveProjection}{$v, \estZ_v$}
        \EndFor
    \EndIf
\EndProcedure
\end{algorithmic}
\end{minipage}
\caption{
    Release of estimates of~$W\bx_u$ for every node~$u$, with common covariance $V LL^T$.
    \textsc{VectorReleaseChildren}($u,\estS, \tau^2$) is the recursive step with fresh noise of covariance $\tau^2 LL^T$, analyzed in \Cref{lem:vector-recursive-step} for $\tau^2 = \tfrac{d_u+1}{d_u}V$, and \textsc{VectorRecursiveProjection}($u, \estS$) applies it recursively down the tree.
    Only the estimates~$\estZ_u$ are released, and the intermediate noisy values~$\mathbf{y}_{v_i}$ are kept secret.
    For $d_u = 1$, the update gives $\estZ_{v_1} = \estS$, so no fresh noise is needed.}
\label{fig:vector-recursive-algorithm}

\bigskip
\begin{minipage}{0.90\linewidth}
\begin{algorithmic}[1]
\Procedure{VectorReleaseChildrenCentered}{$u,\estS,\tau^2$}
    \State let $v_1, \dots, v_{d_u}$ be the children of~$u$, and let $\mathbf{t} = \sum_{i=1}^{d_u} R\bx_{v_i}$ and $\mathbf{s} = \sum_{i=1}^{d_u} W\bx_{v_i}$
    \For{$i = 1, \dots, d_u$}
        \State $\mathbf{\tilde{c}}_{v_i} \gets L(R\bx_{v_i} - \mathbf{t}/d_u + \boldsymbol{\nu}_{v_i}) = W\bx_{v_i} - \mathbf{s}/d_u + L\boldsymbol{\nu}_{v_i}$, where $\boldsymbol{\nu}_{v_i} \sim \mathcal{N}\left(0, \tau^2 I_k \right)$
    \EndFor
    \State $\mathbf{\bar{c}} \gets \tfrac{1}{d_u} \sum_{i=1}^{d_u} \mathbf{\tilde{c}}_{v_i}$
    \For{$i = 1, \dots, d_u$}
        \State $\estZ_{v_i} \gets \estS/d_u + \mathbf{\tilde{c}}_{v_i} - \mathbf{\bar{c}}$; \Release $\estZ_{v_i}$
    \EndFor
\EndProcedure
\end{algorithmic}
\end{minipage}
\caption{
    An alternative implementation of \textsc{VectorReleaseChildren} that adds noise directly to the centered vectors $R\bx_{v_i} - \mathbf{t}/d_u$.
    Run with the same noise, it releases the same estimates as \textsc{VectorReleaseChildren} in \Cref{fig:vector-recursive-algorithm}. It is used in the proof of \Cref{lem:vector-recursive-step}.
    }
\label{fig:vector-centred-algorithm}
\end{figure}

\begin{proof}[Proof of \Cref{lem:vector-recursive-step}]
    We consider an equivalent implementation of \textsc{VectorReleaseChildren}.
    This implementation, shown in \Cref{fig:vector-centred-algorithm} as \textsc{VectorReleaseChildrenCentered}, adds noise directly to the centered vectors $R\bx_{v_i} - \mathbf{t}/d_u$, where $\mathbf{t} = \sum_{j=1}^{d_u} R\bx_{v_j}$.
    Let $\mathbf{s} = \sum_{j=1}^{d_u} W\bx_{v_j} = W\bx_u$ and let $\boldsymbol{\bar{\nu}} = \tfrac{1}{d_u}\sum_{j=1}^{d_u} \boldsymbol{\nu}_{v_j}$ be the mean of the fresh noise vectors.
    In \textsc{VectorReleaseChildren} we have $\mathbf{p} = \tfrac{1}{d_u}(\estS - \mathbf{s}) - L\boldsymbol{\bar{\nu}}$, and in \textsc{VectorReleaseChildrenCentered} we have $\mathbf{\bar{c}} = L\boldsymbol{\bar{\nu}}$, since the centered vectors sum to zero.
    Hence, when run with the same noise, both procedures release
    \[
        \estZ_{v_i} = W\bx_{v_i} + \tfrac{1}{d_u}(\estS - \mathbf{s}) + L(\boldsymbol{\nu}_{v_i} - \boldsymbol{\bar{\nu}})
    \]
    for $i = 1, \dots, d_u$, so they are equivalent.
    Consistency follows since $\sum_{i=1}^{d_u} W\bx_{v_i} = \mathbf{s}$ and $\sum_{i=1}^{d_u}\left(\boldsymbol{\nu}_{v_i} - \boldsymbol{\bar{\nu}} \right) = \mathbf{0}$.
    For accuracy, the error of the~$i$th estimate is
    \[
        \estZ_{v_i} - W\bx_{v_i} = \tfrac{1}{d_u}(\estS - \mathbf{s}) + \tfrac{d_u-1}{d_u}L \boldsymbol{\nu}_{v_i} - \tfrac{1}{d_u}\sum_{j \neq i} L\boldsymbol{\nu}_{v_j} \enspace .
    \]
    All error terms have mean zero, so the estimates are unbiased.
    The fresh noise vectors are independent of~$\estS$ and of each other, with covariance $\tfrac{d_u+1}{d_u}V I_k$, and $Cov(\estS) = V LL^T$, so
    \begin{align*}
        Cov(\estZ_{v_i}) &= \tfrac{1}{d_u^2}V LL^T
            + \left(\tfrac{d_u-1}{d_u}\right)^2 \tfrac{d_u+1}{d_u} V L L^T
            + \tfrac{d_u-1}{d_u^2} \cdot \tfrac{d_u+1}{d_u} V L L^T \\
            &= \left(\tfrac{1}{d_u^2} + \tfrac{d_u^2 - 1}{d_u^2} \left(\tfrac{d_u-1}{d_u} + \tfrac{1}{d_u}\right)\right) V LL^T = V LL^T \enspace .
    \end{align*}

    For privacy, we condition on~$\estS$, that is, we fix its value.
    Let $\bx = \left(\bx_{v_1}, \dots, \bx_{v_{d_u}}\right) \in \R^{d_u m}$ be the concatenation of the child vectors, let $\mathbf{1} \in \R^{d_u}$ be the all-ones vector, and let $P = I_{d_u} - \tfrac{1}{d_u} \mathbf{1}\mathbf{1}^T$.
    Then $(I_{d_u} \otimes R)\bx = (R\bx_{v_1}, \dots, R\bx_{v_{d_u}})$, so the concatenation of the centered vectors is $(P \otimes I_k)(I_{d_u} \otimes R)\bx = (P \otimes R)\bx$.
    \textsc{VectorReleaseChildrenCentered} releases a post-processing of $(P \otimes R)\bx + \boldsymbol{\nu}$, where $\boldsymbol{\nu} = (\boldsymbol{\nu}_{v_1}, \dots, \boldsymbol{\nu}_{v_{d_u}}) \sim \mathcal{N}\left(0, \tfrac{d_u+1}{d_u} V I_{d_u k}\right)$.
    It multiplies each block by~$L$ to obtain $\mathbf{\tilde{c}}_{v_i}$, and computes the estimates from these and~$\estS$.
    Neighboring inputs differ in the vector of one leaf, which changes the vector of at most one child~$v_i$, by a vector~$\mathbf{c}$ with $\|R\mathbf{c}\|_2 \leq \Delta_R$.
    This changes~$\bx$ by $e_i \otimes \mathbf{c}$, where $e_i \in \R^{d_u}$ is a standard basis vector, and
    \begin{align*}
        \| (P \otimes R)(e_i \otimes \mathbf{c})\|_2^2 = \|(e_i - \mathbf{1}/d_u) \otimes R\mathbf{c} \|_2^2 = \tfrac{d_u-1}{d_u}\|R\mathbf{c}\|_2^2 \leq \tfrac{d_u-1}{d_u}\Delta_R^2 \enspace ,
    \end{align*}
    using $\|e_i - \mathbf{1}/d_u\|^2_2 = (1-1/d_u)^2 + (d_u-1)/d_u^2 = \tfrac{d_u-1}{d_u}$ as in the proof of \Cref{lemma:recursive-step}.
    By \Cref{lem:gauss-mech}, releasing $(P \otimes R)\bx + \boldsymbol{\nu}$ satisfies~$\rho_0$-zCDP with
    \(
        \rho_0 = \tfrac{\tfrac{d_u-1}{d_u}\Delta_R^2}{2 \cdot \tfrac{d_u+1}{d_u}V} = \tfrac{\Delta_R^2}{2V} \cdot \tfrac{d_u-1}{d_u+1}
    \).
    The same guarantee holds for $\estZ_{v_1}, \dots, \estZ_{v_{d_u}}$ by post-processing.
\end{proof}

\begin{proof}[Proof of \Cref{lem:multi-level-vector}]
    The root estimate $\estZ_r = W\bx_r + L\boldsymbol{\nu}_r$ is unbiased with covariance $V LL^T$.
    Applying \Cref{lem:vector-recursive-step} top-down shows that all estimates are consistent and unbiased with covariance $V LL^T$.
    The diagonal entries of $V LL^T$ are~$V$ times the squared norms of the rows of~$L$, which are at most $V\|L\|_{2\to\infty}^2$.

    For privacy, fix neighboring inputs.
    They differ in the vector of one leaf, which determines a root-to-leaf path~$P$.
    The vectors of the nodes on~$P$ change by the same vector~$\mathbf{c}$, where $\|R\mathbf{c}\|_2 \leq \Delta_R$, and all other vectors are equal.
    The root estimate is a post-processing of $R\bx_r + \boldsymbol{\nu}_r$, which contributes a privacy loss of at most $\tfrac{\Delta_R^2}{2V}$ by \Cref{lem:gauss-mech}.
    At the~$\ell$th internal node~$u$ on~$P$, which has $d_u = d_\ell(P)$ children, \textsc{VectorReleaseChildren} is applied with the released estimate~$\estZ_u$ as its parent estimate, and by \Cref{lem:vector-recursive-step} it incurs privacy loss $\tfrac{\Delta_R^2}{2V} \cdot \tfrac{d_\ell(P)-1}{d_\ell(P)+1}$.
    Calls to \textsc{VectorReleaseChildren} for nodes not on~$P$ do not affect the privacy loss, by parallel composition.
    Applying \Cref{lem:zcdp-composition} to the releases in the order in which they are made bounds the privacy loss for the neighboring pair by
    \begin{align*}
        \tfrac{\Delta_R^2}{2V} \left(1 + \sum_{\ell=1}^{h(P)} \tfrac{d_\ell(P)-1}{d_\ell(P)+1} \right) \enspace .
    \end{align*}
    Taking the maximum over all root-to-leaf paths yields the result.
\end{proof}

\end{document}